\documentclass[journal,comsoc]{IEEEtran}
\usepackage[T1]{fontenc}

\usepackage{subfigure}
\usepackage{tabularx}
\usepackage{xcolor}
\usepackage{multirow}
\usepackage{booktabs}
\usepackage{array}
\newcolumntype{L}[1]{>{\raggedright\let\newline\\\arraybackslash\hspace{0pt}}m{#1}}
\newcolumntype{C}[1]{>{\centering\let\newline\\\arraybackslash\hspace{0pt}}m{#1}}
\newcolumntype{R}[1]{>{\raggedleft\let\newline\\\arraybackslash\hspace{0pt}}m{#1}}

\usepackage[english]{babel}
\usepackage{amsthm}
\usepackage{amssymb}
\usepackage{mathtools}

\newtheorem{lemma}{Lemma}

\theoremstyle{plain}

\theoremstyle{plain}
\newtheorem{proposition}{Proposition}
\theoremstyle{remark}

\usepackage{cite}

\ifCLASSINFOpdf
   \usepackage[pdftex]{graphicx}
\else
   or other class option (dvipsone, dvipdf, if not using dvips). graphicx
   \usepackage[dvips]{graphicx}
   \graphicspath{{../eps/}}
   \DeclareGraphicsExtensions{.eps}
\fi
\usepackage{tikz}
\usepackage[normalem]{ulem}

\usepackage{amsmath}
\usepackage{bm}       
\newcommand{\Tt}{^{\mathrm{T}}} 

\usepackage[cmintegrals]{newtxmath}
\usepackage{algorithmic}
\usepackage{multicol}
\usepackage{algorithm}

\usepackage{verbatim}

\usepackage{array}
\usepackage{makecell}

\usepackage[pagewise]{lineno}
\usepackage{upgreek}

\begin{document}
\abovedisplayshortskip=1pt
\belowdisplayshortskip=1pt
\abovedisplayskip=1pt
\belowdisplayskip=1pt
\textfloatsep=1pt
\floatsep=1pt
\intextsep=1pt

\setcounter{figure}{0}
\renewcommand{\figurename}{Fig.}
\renewcommand{\thefigure}{\arabic{figure}}
\title{Sensing-in-the-Loop ISAC: Joint TX and RX I/Q Imbalance Compensation from Target Echoes}
%
%

\author{Dongil~Yang,~\IEEEmembership{Student Member,~IEEE,} Seongjin~Choi,~\IEEEmembership{Member,~IEEE} and Kawon~Han,~\IEEEmembership{Member,~IEEE} 

\thanks{D. Yang and K. Han are with the Department of Electrical Engineering, Ulsan National Institute of Science and Technology (UNIST), Ulsan, South Korea (emails:\{dongil1223, kawon.han\}@unist.ac.kr).}
\thanks{S. Choi is with the Department of Civil, Environmental, and Geo-Engineering, University of Minnesota Twin Cities, Minneapolis, MN 55455 USA.}}

\maketitle

\begin{abstract}
In a monostatic orthogonal frequency-division multiplexing (OFDM) integrated sensing and communication (ISAC) transceiver, in-phase/quadrature imbalance (IQI) in the transmitter (TX) and receiver (RX) generates a conjugate image of each subcarrier at its mirror frequency. In sensing, these images increase overall sidelobe levels in the range-Doppler map and create a ghost target at the opposite Doppler of a true target. In communication, the TX image increases the bit error rate (BER) at the user. Existing solutions to overcome IQI require loopback paths, dedicated pilots, or specially designed waveforms, and some estimate only the combined channel-hardware effect. Beyond these approaches, as a new opportunity in ISAC, we propose a sensing-in-the-loop (SIL) framework that exploits sensing echoes to estimate the TX and RX IQI coefficients from a moving target and feeds them back to the compensators. For a moving target, the true echo and its images have different combinations of Doppler sign and random data payload. With the known payload, the sensing receiver can therefore separate the TX and RX images on each mirror-subcarrier pair and estimate the IQI coefficient of each chain across the OFDM band. We derive the output signal-to-interference-plus-noise ratio (SINR) of each target in closed form, which reveals its dependence on the modulation constellation and IQI. Simulations show that the proposed SIL-IQI framework achieves accurate frequency-selective IQI estimation, improved weak-target detection, and a downlink BER close to that of ideal hardware without a dedicated training frame or additional hardware element. Over-the-air experiments with a 60-GHz OFDM-ISAC prototype demonstrate the effectiveness of the SIL approach.
\end{abstract}


%
\IEEEpeerreviewmaketitle

\section{Introduction}
\IEEEPARstart{I}{ntegrated} sensing and communication (ISAC) in 6G networks enables simultaneous data transmission and environmental sensing by sharing hardware, spectrum, and waveform \cite{liu2022integrated,luo2025isac,han2026next,liu2020joint}. Orthogonal frequency-division multiplexing (OFDM) is particularly attractive for ISAC because of its efficient equalization over frequency-selective channels, compatibility with existing cellular standards, and simple range-Doppler processing using two-dimensional Fourier transforms \cite{sturm2011waveform,prasad2004ofdm,zhang2021overview,kumari2017ieee}. At a monostatic ISAC node, the same data frames used for communication also probe the surrounding environment, and their echoes are processed to estimate target range and Doppler using the known transmitted payload \cite{liu2025sensing,han2026ofdm,yang2026constellation}.

In practice, however, hardware impairments distort the transmitted and received signals, degrading both communication and sensing performance \cite{schenk2007performance,bourdoux2018iq}. In-phase/quadrature imbalance (IQI) arises from gain and phase mismatches between the I/Q branches of a direct-conversion transceiver \cite{razavi1997design}. These mismatches introduce a conjugate image term of the signal at its mirror frequency \cite{tarighat2005compensation}. IQI occurs separately in the transmitter (TX) and receiver (RX) chains and can vary across the signal bandwidth \cite{anttila2008frequency,anttila2008circularity}. In OFDM, the resulting coupling between mirror subcarriers generates image interference that degrades communication reception and can obscure weak targets and generate ghost targets in the range-Doppler map \cite{schweizer2020iq,lang2024ofdm}.

\begin{figure*}[t!]
    \centering
    \subfigure[]{%
        \parbox[b][0.325\textwidth][c]{0.32\textwidth}{\centering
        \includegraphics[width=0.32\textwidth]{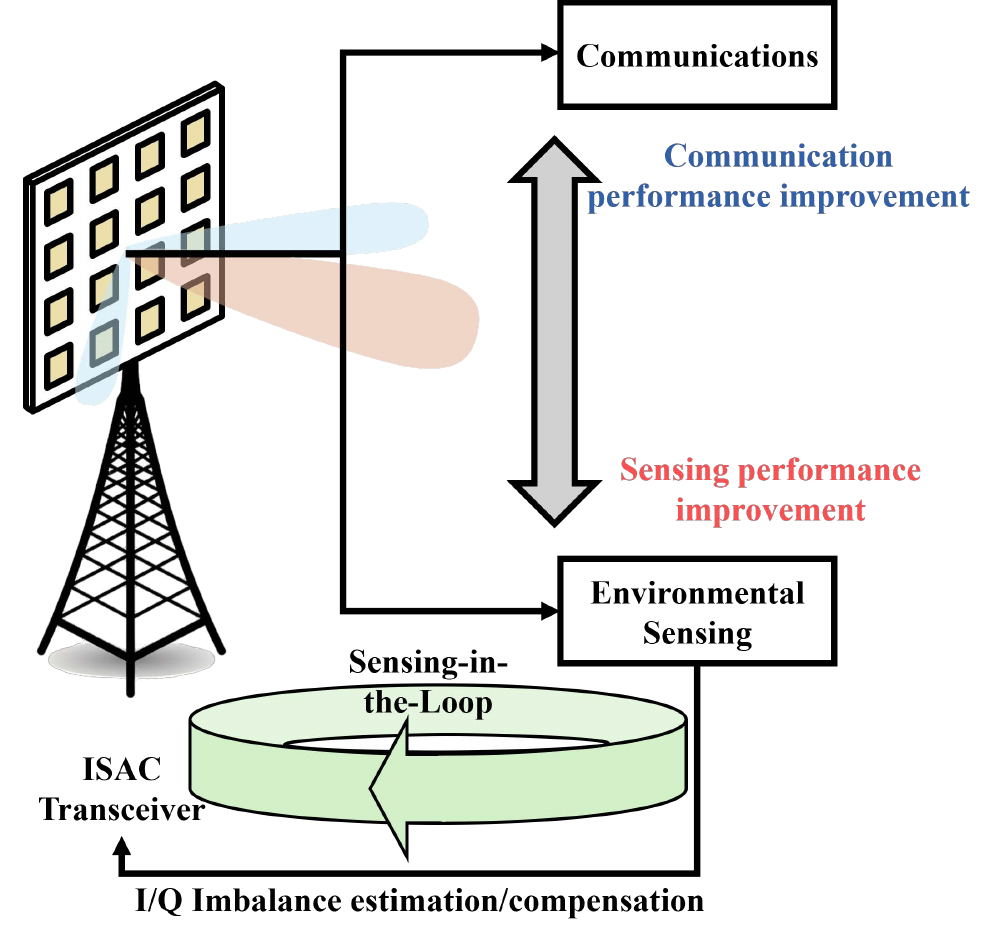}}%
    }\hfill
    \subfigure[]{%
        \includegraphics[width=0.65\textwidth]{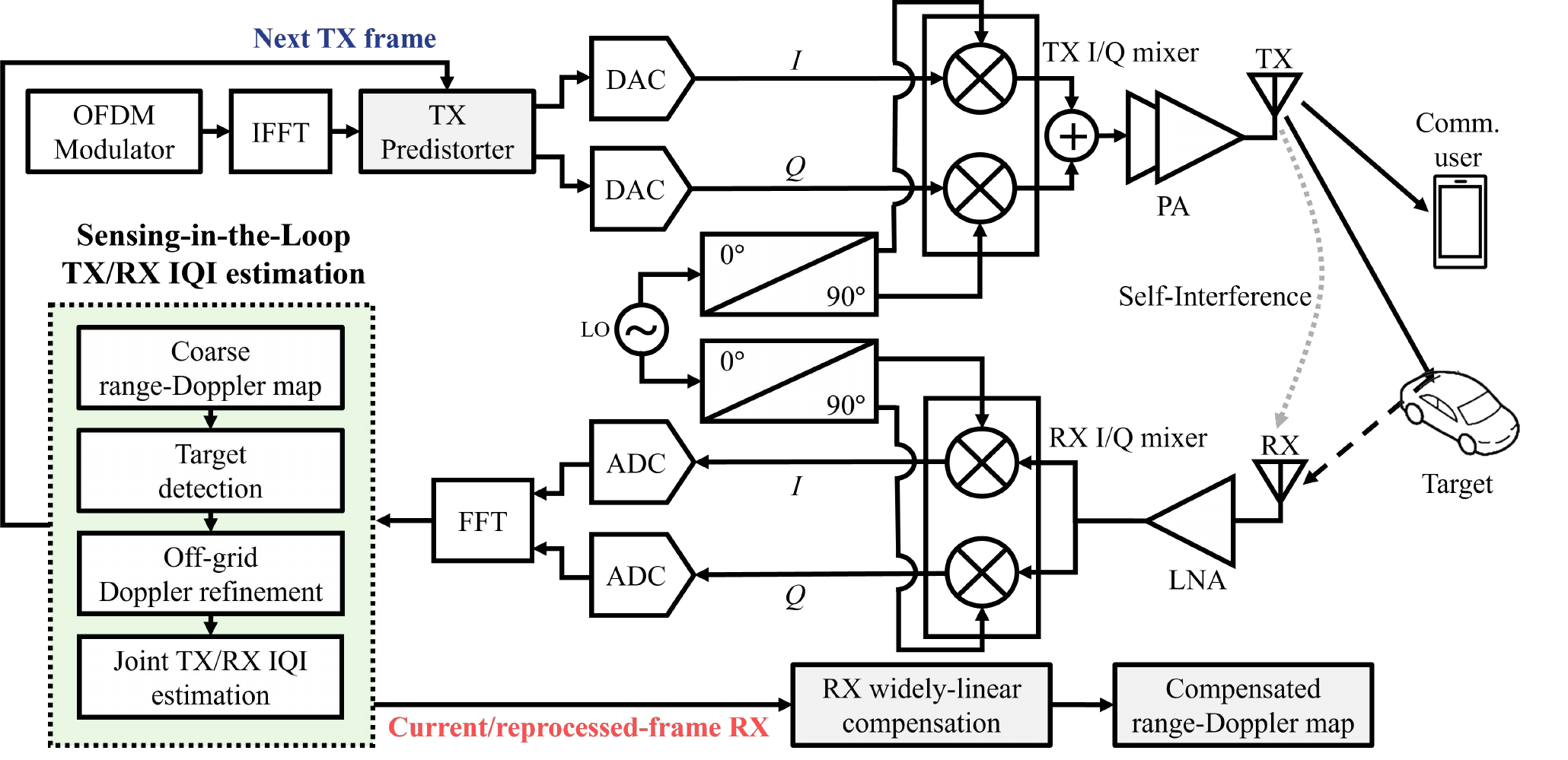}%
    }
    \caption{(a) Proposed sensing-in-the-loop IQI compensation framework in ISAC and (b) the system block diagram with the processing flow of the joint TX/RX IQI estimation and compensation.}
    \label{Fig::1}
\end{figure*}

\subsection{Related Works}

In OFDM communication, IQI-induced interference between mirror subcarriers degrades the bit error rate (BER). Previous studies estimate RX IQI from known training symbols and cancel the conjugate image in the received samples \cite{tubbax2005compensation}, or jointly equalize each subcarrier and the conjugate of its mirror to recover the intended symbols \cite{tarighat2005compensation,schuchert2001novel}. Other receiver-side approaches use the statistics of the received samples to separate the desired signal from image interference \cite{valkama2001advanced,anttila2008circularity,paireder2021enhanced}. Receiver-side equalization has also been extended to compensate the combined effects of TX IQI, RX IQI, and carrier frequency offset \cite{tandur2007joint}. These approaches improve symbol recovery, but since a communication receiver observes only the combined effect of TX IQI, the channel, and RX IQI, they do not compensate TX IQI to reduce the image component in the transmitted signal. Separate TX predistortion and RX correction have also been obtained from training-based channel estimates by exploiting differences between the channel responses on mirror subcarriers \cite{tarighat2007joint}. However, this separation relies on sufficient frequency diversity in a multipath channel. Other TX predistortion methods compare the known transmitted samples with an observation of the transmitter output via an internal loopback path to estimate frequency-selective compensation coefficients \cite{anttila2008frequency,ding2008compensation}, increasing hardware complexity for observing the transmitter output.

In OFDM radar, RX IQI can be estimated from the received echoes and compensated by filtering their complex conjugates to cancel receiver-generated image components \cite{schweizer2020iq}. This approach suppresses the associated ghost targets, however, since the blind receiver-side filtering cannot separate TX- and RX-induced images from the received echoes, it cannot estimate the TX IQI to eliminate the image component radiated by the transmitter. Waveform designs instead impose conjugate relations between the transmitted symbols on mirror subcarriers, so that image responses appear at prescribed range or Doppler offsets \cite{bourdoux2018iq,lang2024ofdm}. The range-shifted design places the image outside the intended sensing interval at the cost of reducing the usable range \cite{bourdoux2018iq}. The Doppler-shifted design preserves the maximum unambiguous range and is designed to distinguish ghost targets through the inconsistency between their apparent velocities and range changes across successive frames \cite{lang2024ofdm}. This distinction relies on tracking across frames. Both waveform structures can support communication, but their mirror-symbol relations introduce redundancy and reduce the number of independent data symbols for a given OFDM grid \cite{lang2024ofdm}, reducing communication throughput. Moreover, by coupling mirror subcarriers instead of exploiting independent random data payloads, they only control the locations of sensing artifacts without estimating separate coefficients for TX and RX image compensation. In OFDM joint communications and sensing (JCAS), the TX-to-RX leakage and additional strong returns provide the parameters of a frequency-independent TX and RX IQI model, and these parameters correct the sensing data \cite{meingassner2026tx}. This correction lowers the IQI-induced floor, but its dependence on the IQI parameters and the payload modulation is not analytically characterized. Moreover, the TX and RX images of the leakage and other zero-Doppler returns overlap on each subcarrier, so the TX and RX IQI are separated only through the frequency-independent parameters, leaving their frequency-dependent part uncompensated.

Beyond OFDM systems, IQI-induced artifacts have also been addressed in continuous-wave radars. In frequency-modulated continuous-wave (FMCW) radar, the RX gain and phase errors are estimated from the received signal without test signals and then compensated \cite{coluccia2016estimation}, but the method is limited to frequency-independent IQI. In phase-modulated continuous-wave (PMCW) radar, a progressive phase rotation of the transmitted code attenuates the IQI-induced component through the accumulation of successive range profiles \cite{bauduin2022pmcw}, and a U-Net guided by reference signals of the detected targets suppresses IQI-induced ghost targets in multitarget scenes \cite{kim2026ghost}. However, the former requires a modified transmit code, the latter relies on the targets detected in the distorted range-Doppler map, and neither estimates the IQI itself. Furthermore, these radar-only methods do not address the TX image that degrades the downlink in ISAC.

\subsection{Motivation and Contributions}

In summary, existing IQI compensation methods either require dedicated training frames, internal loopback hardware, or frequency-independent assumptions, or they sacrifice communication throughput through constrained waveforms without isolating separate TX and RX IQI coefficients for joint compensation. Consequently, random data payload-based OFDM ISAC motivates joint TX and RX IQI compensation that preserves independent payload transmission without an additional transmitter-output observation path or a dedicated IQI training frame. A joint treatment is important because TX IQI affects both sensing and downlink communication, whereas RX IQI further distorts the received sensing echoes. The echoes and known transmitted payload already available at the ISAC node provide information about both impairments. The remaining task is to separate their frequency-selective IQI coefficients from the unknown target reflectivity and propagation channel, so that the existing sensing function can support IQI compensation before transmission and after reception.

To address these challenges, we introduce the sensing-in-the-loop (SIL) IQI compensation shown in Fig.~\ref{Fig::1}, which exploits environmental sensing echoes as a medium for extracting hardware impairment information. TX IQI generates a mirror component before transmission, whereas RX IQI generates another mirror component after the target echo is received. The sensing echo therefore contains information about both radio-frequency chains' distortion. SIL estimates the TX and RX IQI coefficients from moving-target echoes and compensates both chains digitally, without a dedicated training waveform, a reference reflector, or an internal loopback path. Unlike conventional ISAC designs, the proposed framework leverages sensing not only for environmental perception but also for hardware calibration, thereby enhancing communication performance.

The main contributions of this paper are summarized as follows.

\begin{itemize}

\item We develop a frequency-selective OFDM sensing model that describes the joint effect of TX and RX IQI. A physical target produces not only the target echo but also random data payload-dependent sidelobes that spread over the range-Doppler map and a ghost target at the opposite Doppler. For a multi-target scene with stationary clutter and TX-to-RX self-interference, we derive the output signal-to-interference-plus-noise ratio (SINR) of each target in closed form. It shows that the IQI-induced interference and the noise after reciprocal filtering grow with the inverse second moment of the payload symbols.

\item We propose a joint TX/RX IQI estimator that uses the echo of a moving target and the known transmitted payload. Since the target motion separates the TX and RX images into opposite Doppler frequencies while the independent random data payloads distinguish same-Doppler components across mirror subcarriers, all four signal components become separable. By comparing the target and image components on each pair of mirror subcarriers, the estimator obtains the frequency-selective TX and RX IQI coefficients. The estimator then refines the target velocity and recomputes the coefficients at the refined velocity.

\item We convert the estimated TX and RX IQI coefficients into digital compensators for the two radio-frequency chains. The TX compensator predistorts subsequent transmitted frames, whereas the RX compensator removes the RX image from the sensing data. 

\item Finally, we validate the proposed method through over-the-air experiments with a $60$-GHz OFDM-ISAC prototype. The TX and RX IQI coefficients estimated from the echo of a moving person follow the frequency-dependent responses, and the compensation suppresses the ghost to the level of ideal hardware while improving the downlink error vector magnitude (EVM) and BER, thereby enhancing both sensing and communication performance.

\end{itemize}

\emph{Notation:} Scalars, vectors, and matrices are denoted by lightface, bold lowercase, and bold uppercase symbols. $(\cdot)^*$, $(\cdot)\Tt$, $(\cdot)^\mathrm H$, and $(\cdot)^\dagger$ denote conjugation, transpose, Hermitian transpose, and the pseudo-inverse. $\mathbb E\{\cdot\}$ denotes expectation, $\operatorname{Re}\{\cdot\}$ the real part, $\operatorname{tr}\{\cdot\}$ the trace, $\|\cdot\|_2$ the Euclidean norm, and $\delta_{mm'}$ the Kronecker delta. $\mathbf 1_M$ and $\mathbf I_M$ denote the all-ones vector and the identity matrix, and $\operatorname{diag}(\cdot)$ forms a diagonal matrix.

\section{System Model}
\label{sec:model}

\subsection{OFDM Frame Structure}

An OFDM frame contains $N$ subcarriers and $M$ consecutive OFDM symbols indexed by $n\in\{-N/2,\ldots,-1,1,\ldots,N/2\}$ and $m\in\{0,\ldots,M-1\}$, respectively. The subcarrier spacing is $\Delta f$, the useful symbol duration is $T_{\rm u}=1/\Delta f$, and the total symbol duration including the cyclic prefix (CP) of duration $T_{\rm cp}$ is $T_{\rm sym}=T_{\rm u}+T_{\rm cp}$. Subcarrier $n$ has the baseband frequency $f_n=n\Delta f$, so the subcarriers are symmetric about zero frequency. All sums over $n$ in the following exclude $n$ = 0. The frequency-domain symbol transmitted on the resource element (RE) $(n,m)$ is a random communication symbol $X_m[n]$, independent across subcarriers and symbols with unit power and inverse second moment $\nu_{-2}$,
\begin{equation}
\mathbb{E}\{|X_m[n]|^2\}=1,\qquad \nu_{-2}=\mathbb E\{|X_m[n]|^{-2}\},
\label{eq:txsymbol}
\end{equation}
where $\nu_{-2}$ equals one for a constant-modulus constellation and exceeds one otherwise \cite{han2026ofdm}.

\subsection{Frequency-Selective TX and RX IQI}

Amplitude and phase mismatches between the in-phase and quadrature branches prevent a direct-conversion front end from perfectly rejecting the conjugate image. The front-end output contains the signal and a residual copy of its complex conjugate \cite{tarighat2005compensation,anttila2008frequency}. Conjugation moves a component at frequency $f_n$ to the frequency $-f_n$ of subcarrier $-n$. Subcarrier $n$ therefore also carries the conjugate of the symbol on subcarrier $-n$ and vice versa. We refer to $-n$ as the mirror of $n$. IQI thus couples each subcarrier only with its mirror. The $N$ subcarriers form $N/2$ mirror pairs $(1,-1)$, $\ldots$, $(N/2,-N/2)$. Each pair is the unit for describing and compensating IQI \cite{lang2024ofdm}. With TX IQI, the symbol transmitted by the base station (BS) on subcarrier $n$ becomes \cite{anttila2008frequency}
\begin{equation}
X_{{\rm TX},m}[n]=\alpha_{\rm TX}[n]X_m[n]
+\beta_{\rm TX}[n]X_m^*[-n],
\label{eq:txiqi}
\end{equation}
where $\alpha_{\rm TX}[n]$ and $\beta_{\rm TX}[n]$ are the direct and image responses. We define the TX IQI coefficient as
\begin{equation}
\kappa_{\rm TX}[n]=\frac{\beta_{\rm TX}[n]}{\alpha_{\rm TX}[n]},
\label{eq:btratio}
\end{equation}
and its image-rejection ratio (IRR) is ${\rm IRR}_{\rm TX}[n]=-20\log_{10}|\kappa_{\rm TX}[n]|$.

Let $R_m[n]$ denote the baseband-equivalent sensing echo before the RX I/Q mixer. With RX IQI, the digital output of the sensing receiver is \cite{tarighat2005compensation,anttila2008circularity}
\begin{equation}
Y_m[n]=\alpha_{\rm RX}[n]R_m[n]+\beta_{\rm RX}[n]R_m^*[-n],
\label{eq:rxiqi}
\end{equation}
where the second term is the RX image. We define the RX IQI coefficient as
\begin{equation}
\kappa_{\rm RX}[n]=\frac{\beta_{\rm RX}[n]}{\alpha_{\rm RX}^*[-n]},
\label{eq:qrratio}
\end{equation}
and its IRR is ${\rm IRR}_{\rm RX}[n]=-20\log_{10}|\kappa_{\rm RX}[n]|$. At $f_n$, the I and Q branches differ in amplitude by a factor $g[n]$ and in phase by $90^\circ+\phi[n]$, and either coefficient satisfies \cite{anttila2008frequency,anttila2008circularity}
\begin{equation}
|\kappa[n]|^2=\frac{1+g^2[n]-2g[n]\cos\phi[n]}{1+g^2[n]+2g[n]\cos\phi[n]}.
\label{eq:irrMismatch}
\end{equation}
The IQI coefficients in \eqref{eq:btratio} and \eqref{eq:qrratio} are the quantities required for digital TX and RX compensation, and the proposed method therefore estimates these coefficients rather than the individual mixer responses.

\subsection{Communication Signal Model}

The signal received by the communication user is
\begin{equation}
Y_{{\rm DL},m}[n]=H_{{\rm DL},m}[n]X_{{\rm TX},m}[n]+Z_{{\rm DL},m}[n],
\label{eq:downlinkmodel}
\end{equation}
where $H_{{\rm DL},m}[n]$ is the frequency response of the downlink channel and $Z_{{\rm DL},m}[n]$ is the noise. One-tap equalization by $H_{{\rm DL},m}[n]\alpha_{\rm TX}[n]$ gives $X_m[n]+\kappa_{\rm TX}[n]X_m^*[-n]$ plus noise. The second term is the TX image of the mirror symbol. It remains after equalization with power $|\kappa_{\rm TX}[n]|^2$ relative to the desired symbol and limits the communication performance.

\subsection{Monostatic Sensing under Joint TX/RX IQI}

In the following, we express the range-Doppler artifacts through $\kappa_{\rm TX}[n]$ and $\kappa_{\rm RX}[n]$, and estimate both from a moving-target echo. Let us assume that $K$ targets exist in the illuminated scene. Target $k$ has the round-trip delay $\tau_k$, the range $r_k=c\tau_k/2$, and the frequency response
\begin{equation}
H_k[n]=h_k e^{-j2\pi f_n\tau_k},
\label{eq:targetchannel}
\end{equation}
where $c$ is the speed of light. The complex echo amplitude $h_k$ accounts for the radar cross section (RCS) of the target and the round-trip path loss. The radial velocity $v_k$ induces a phase shift $4\pi f_{\rm c}T_{\rm sym}v_k/c$ between consecutive OFDM symbols, where $f_{\rm c}$ is the carrier frequency. Symbol $m$ thus carries the slow-time response $d_m(v_k)=e^{j4\pi f_{\rm c}mT_{\rm sym}v_k/c}$. After CP removal and the per-symbol FFT, the echo before RX IQI is
\begin{equation}
R_m[n]=\Bigl(\sum\limits_{k=1}^{K}H_k[n]d_m(v_k)+H_0[n]\Bigr)X_{{\rm TX},m}[n]+Z_m[n],
\label{eq:prerx}
\end{equation}
where $Z_m[n]\sim\mathcal{CN}(0,\sigma^2)$ is the receiver noise and $H_0[n]$ is the combined zero-Doppler response of the self-interference leaking directly from the TX to the RX and of the stationary clutter. Substituting \eqref{eq:prerx} into \eqref{eq:rxiqi} gives the received signal of target $k$ as
\begin{equation}
\begin{aligned}
Y_{k,m}[n]={}&\alpha_{\rm RX}[n]H_k[n]d_m(v_k)X_{{\rm TX},m}[n]\\
&+\beta_{\rm RX}[n]H_k^*[-n]d_m^*(v_k)X_{{\rm TX},m}^*[-n]+Z_{{\rm RX},m}[n],
\end{aligned}
\label{eq:rangeCellEcho}
\end{equation}
where the RX image term conjugates the echo on the mirror subcarrier and therefore carries $H_k^*[-n]$ and $d_m^*(v_k)$. Expanding $X_{{\rm TX},m}[n]$ by \eqref{eq:txiqi} and its mirror conjugate $X_{{\rm TX},m}^*[-n]=\alpha_{\rm TX}^*[-n]X_m^*[-n]+\beta_{\rm TX}^*[-n]X_m[n]$ then gives
\begin{equation}
\begin{aligned}
&Y_{k,m}[n]\\[-2pt]
&=\underbrace{c_{1,k}[n]X_m[n]d_m(v_k)}_{\mathclap{\text{\scriptsize Target echo, }+v_k}}
+\underbrace{c_{2,k}[n]X_m^*[-n]d_m(v_k)}_{\mathclap{\text{\scriptsize TX image, }+v_k}}\\
&+\underbrace{c_{3,k}[n]X_m^*[-n]d_m^*(v_k)}_{\mathclap{\text{\scriptsize RX image, }-v_k}}
+\underbrace{c_{4,k}[n]X_m[n]d_m^*(v_k)}_{\mathclap{\text{\scriptsize TX and RX image, }-v_k}}\\
&+\underbrace{Z_{{\rm RX},m}[n]}_{\mathclap{\text{\scriptsize Receiver noise}}},
\end{aligned}
\label{eq:fourpath}
\end{equation}
with the output noise
\begin{equation}
Z_{{\rm RX},m}[n]=
\alpha_{\rm RX}[n]Z_m[n]+\beta_{\rm RX}[n]Z_m^*[-n]
\label{eq:rxoutputnoise}
\end{equation}
and the path coefficients
\begin{subequations}\label{eq:pathCoefficients}
\begin{align}
c_{1,k}[n]&=\alpha_{\rm RX}[n]\alpha_{\rm TX}[n]H_k[n],\\
c_{2,k}[n]&=\alpha_{\rm RX}[n]\beta_{\rm TX}[n]H_k[n],\\
c_{3,k}[n]&=\beta_{\rm RX}[n]\alpha_{\rm TX}^*[-n]H_k^*[-n],\\
c_{4,k}[n]&=\beta_{\rm RX}[n]\beta_{\rm TX}^*[-n]H_k^*[-n].
\end{align}
\end{subequations}
Table~\ref{tab:fourPaths} summarizes the four paths with their symbols and velocities. From \eqref{eq:btratio} and \eqref{eq:qrratio},
\begin{subequations}\label{eq:relations}
\begin{align}
c_{2,k}[n]&=\kappa_{\rm TX}[n]c_{1,k}[n],\label{eq:relTX}\\
c_{3,k}[n]&=\kappa_{\rm RX}[n]c_{1,k}^*[-n],\label{eq:relRX}\\
c_{4,k}[n]&=\kappa_{\rm RX}[n]\kappa_{\rm TX}^*[-n]c_{1,k}^*[-n].\label{eq:relGhost}
\end{align}
\end{subequations}
The target response and the direct gains thus appear only in $c_{1,k}[n]$, and the power of the ghost coefficient relative to the true target coefficient is given by
\begin{equation}
\frac{|c_{4,k}[n]|^2}{|c_{1,k}[n]|^2}
=|\kappa_{\rm RX}[n]|^2|\kappa_{\rm TX}[-n]|^2
\frac{|c_{1,k}[-n]|^2}{|c_{1,k}[n]|^2}.
\label{eq:oppositeDopplerPower}
\end{equation}

\begin{table}[!t]
\caption{Four signal paths produced by joint TX/RX IQI for target $k$.}
\label{tab:fourPaths}
\centering
\fontsize{6.3}{7.8}\selectfont
\setlength{\tabcolsep}{1.5pt}
\renewcommand{\arraystretch}{1.18}
\begin{tabularx}{\columnwidth}{@{}L{0.43in}L{1.32in}C{0.39in}C{0.35in}X@{}}
\toprule
Path & Coefficient & Symbol & Velocity &
\makecell[l]{Filtered result}\\
\midrule
\makecell[l]{Target echo} &
\makecell[l]{$c_{1,k}[n]=\alpha_{\rm RX}[n]\alpha_{\rm TX}[n]H_k[n]$} &
$X_m[n]$ & $+v_k$ & Coherent true target\\
TX image &
\makecell[l]{$c_{2,k}[n]=\alpha_{\rm RX}[n]\beta_{\rm TX}[n]H_k[n]$} &
$X_m^*[-n]$ & $+v_k$ & IQI-induced interf.\\
RX image &
\makecell[l]{$c_{3,k}[n]=\beta_{\rm RX}[n]\alpha_{\rm TX}^*[-n]H_k^*[-n]$} &
$X_m^*[-n]$ & $-v_k$ & IQI-induced interf.\\
\makecell[l]{Joint image} &
\makecell[l]{$c_{4,k}[n]=\beta_{\rm RX}[n]\beta_{\rm TX}^*[-n]H_k^*[-n]$} &
$X_m[n]$ & $-v_k$ &
Coherent ghost target\\
\bottomrule
 \end{tabularx}
\end{table}

\subsection{Sensing Performance under Joint TX/RX IQI}

For sensing processing, we adopt reciprocal filtering (RF), which divides each received sample by the known symbol and thus removes the sidelobes caused by random data payloads \cite{sturm2011waveform,han2026ofdm}. With $\widetilde Y_m[n]=Y_m[n]/X_m[n]$, $\widetilde Z_m[n]=Z_{{\rm RX},m}[n]/X_m[n]$, and the data payload-dependent multiplier $\rho_m[n]=X_m^*[-n]/X_m[n]$, \eqref{eq:fourpath} becomes
\begin{equation}
\begin{aligned}
\widetilde Y_{k,m}[n]={}&\bigl(c_{1,k}[n]+c_{2,k}[n]\rho_m[n]\bigr)d_m(v_k)\\
&+\bigl(c_{4,k}[n]+c_{3,k}[n]\rho_m[n]\bigr)d_m^*(v_k)+\widetilde Z_m[n].
\end{aligned}
\label{eq:normalizedfourpath}
\end{equation}
The division removes the payload from the $c_{1,k}[n]$ and $c_{4,k}[n]$ terms, and both terms therefore stay coherent over slow time. The $c_{4,k}[n]$ term thus forms the ghost at the opposite velocity. The $c_{2,k}[n]$ and $c_{3,k}[n]$ terms keep the multiplier $\rho_m[n]$, which changes from symbol to symbol. These terms therefore spread over the range-Doppler map as IQI-induced interference. The power of this interference grows with the inverse second moment $\nu_{-2}$ in \eqref{eq:txsymbol}. For the whole scene in \eqref{eq:prerx}, the RF output is $\widetilde Y_m[n]=a_m[n]+b_m[n]\rho_m[n]+\widetilde Z_m[n]$, where
\begin{align}
a_m[n]&=\sum\limits_{k=0}^{K}\bigl(c_{1,k}[n]d_m(v_k)+c_{4,k}[n]d_m^*(v_k)\bigr),
\label{eq:aterm}\\
b_m[n]&=\sum\limits_{k=0}^{K}\bigl(c_{2,k}[n]d_m(v_k)+c_{3,k}[n]d_m^*(v_k)\bigr).
\label{eq:bterm}
\end{align}
Here, $a_m[n]$ contains the payload-independent target responses, while $b_m[n]\rho_m[n]$ contains the image components that depend on the payload. The indices $k=1,\ldots,K$ refer to the individual targets, and we use $k=0$ for $H_0[n]$. Setting $v_0=0$ gives $d_m(v_0)=1$. The coefficients $c_{1,0}[n],\ldots,c_{4,0}[n]$ are obtained from \eqref{eq:pathCoefficients} by replacing $H_k[n]$ with $H_0[n]$. The range-Doppler output parameterized by delay and radial velocity is obtained by an IDFT over the subcarriers and a DFT over the OFDM symbols with the normalization factor $1/(NM)$,
\begin{equation}
\mathcal R(\tau,v)=\frac{1}{NM}\sum\limits_{\substack{n=-N/2}}^{N/2}\sum\limits_{m=0}^{M-1}\widetilde Y_m[n]e^{j2\pi(f_n\tau-2f_{\rm c}mT_{\rm sym}v/c)}.
\label{eq:rdOutput}
\end{equation}
At the true $(\tau_k,v_k)$, the complex amplitudes of the desired echo and the remaining payload-independent interference are defined as

\begin{subequations}\label{eq:SkDk}
\begin{align}
S_k&=\frac{1}{N}\sum\limits_{\substack{n=-N/2}}^{N/2} c_{1,k}[n]e^{j2\pi f_n\tau_k},
\label{eq:Sk}\\
D_k&=\frac{1}{NM}\sum\limits_{\substack{n=-N/2}}^{N/2}\sum\limits_{m=0}^{M-1}a_m[n]e^{j2\pi(f_n\tau_k-2f_{\rm c}mT_{\rm sym}v_k/c)}-S_k,
\label{eq:Dk}
\end{align}
\end{subequations}
respectively. We define the output SINR of target $k$ as
\begin{equation}
{\rm SINR}_k=\frac{|S_k|^2}{\mathbb E\{|\mathcal R(\tau_k,v_k)-S_k|^2\}},
\label{eq:sinrdef}
\end{equation}
where the expectation is over the random payload and noise for a given scene and given IQI responses.

\begin{proposition}
\label{prop:modulationFloor}
The output SINR \eqref{eq:sinrdef} of target $k$ is
\begin{equation}
{\rm SINR}_k=\frac{|S_k|^2}{|D_k|^2+\mathcal F(\tau_k)+\frac{\nu_{-2}}{N^2M}\sum\limits_{\substack{n=-N/2}}^{N/2}\sigma_{\rm RX}^2[n]},
\label{eq:multiFloor}
\end{equation}
where $\sigma_{\rm RX}^2[n]=\sigma^2(|\alpha_{\rm RX}[n]|^2+|\beta_{\rm RX}[n]|^2)$ and
\begin{equation}
\begin{aligned}
\mathcal F(\tau)={}&\frac{1}{N^2M^2}\sum\limits_{\substack{n=-N/2}}^{N/2}\sum\limits_{m=0}^{M-1}\Bigl(\nu_{-2}|b_m[n]|^2\\
&\qquad+\operatorname{Re}\{b_m[n]b_m^*[-n]e^{j4\pi f_n\tau}\}\Bigr).
\end{aligned}
\label{eq:Fterm}
\end{equation}
\end{proposition}
\begin{IEEEproof}
See Appendix~\ref{app:modulationfloor}.
\end{IEEEproof}

\begin{figure}[t!]
    \centering
    \includegraphics[width=\columnwidth]{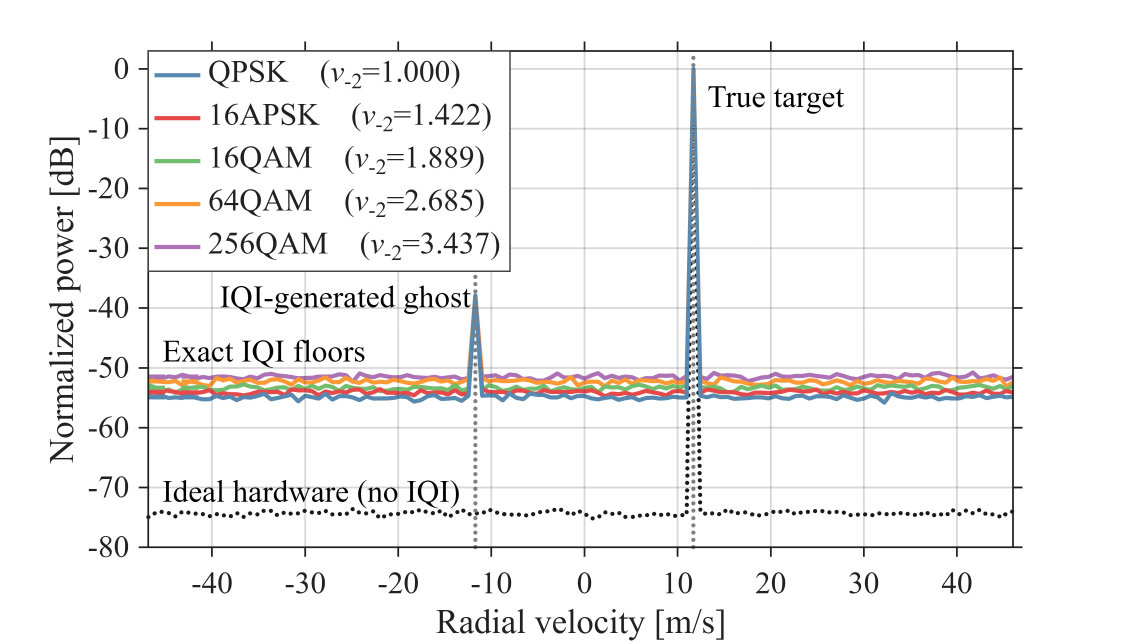}
    \caption{Velocity profiles at the range of a single moving target under joint TX/RX IQI for different modulation schemes.}
    \label{Fig::2}
\end{figure}

The first term, $|D_k|^2$, is the power of the payload-independent interference at $(\tau_k,v_k)$. This interference consists of the range-Doppler sidelobes of the other target echoes, the IQI ghosts, and the zero-Doppler return. The second term, $\mathcal F(\tau_k)$, is the mean power of the payload-dependent IQI interference, including cross terms between returns. Under the independent-symbol model, it is independent of the evaluated velocity. The third term is the output noise power after RX IQI and RF processing, summed over all subcarriers and OFDM symbols. Both the second and third terms increase with $\nu_{-2}$, and a constellation with a larger $\nu_{-2}$ therefore lowers the output SINR. Fig.~\ref{Fig::2} illustrates this modulation dependence for a single moving target.

\section{Joint TX/RX IQI Estimation From Moving-Target Echoes}
\label{sec:iqiEstimation}

Section~\ref{sec:model} showed that a moving target produces four signal components under joint TX/RX IQI. This section investigates how a moving-target echo and the known payload symbols are used to estimate the TX and RX IQI coefficients without knowledge of the target response. The target velocity and the payload separate the target and image components, after which the velocity estimate is refined. The final IQI coefficient estimates are obtained by combining the estimates across subcarriers.

The estimation task can now be stated explicitly. Using the known payload symbols and the received samples on each mirror-subcarrier pair, the BS estimates $\kappa_{\rm TX}[n]$ and $\kappa_{\rm RX}[n]$, which describe the magnitude and phase of the conjugate images generated by the TX and the RX. Once they are known, the transmitter can predistort its symbols to undo its own imbalance during radiation, and the receiver can remove its image from the digitized samples. Each measured coefficient also contains the unknown target response $H_k[n]$ and therefore cannot be interpreted directly as a hardware response. However, each image coefficient can be paired with a desired coefficient containing the same target response or its conjugate, as \eqref{eq:relations} shows. Dividing the corresponding estimated coefficients cancels this common factor and isolates either $\kappa_{\rm TX}[n]$ or $\kappa_{\rm RX}[n]$. A moving target produces distinct slow-time phase progressions at the true and opposite velocities, while the known payload sequences on $n$ and $-n$ distinguish components with the same velocity.

\subsection{Separation of Target, Image, and Zero-Doppler Components}

The goal is to estimate the IQI coefficients $\kappa_{\rm TX}[n]$ and $\kappa_{\rm RX}[n]$ from the moving-target echo, without prior knowledge of the target. To this end, we first separate the target, image, and zero-Doppler components of the echo on each subcarrier. Its coarse velocity $\widehat v_k^{(0)}$ is the velocity of the strongest peak of $|\mathcal R(\tau,v)|^2$ in \eqref{eq:rdOutput} outside the zero-Doppler bin. The estimator uses the received samples $Y_m[n]$ on each subcarrier over the $M$ symbols. The coefficients in \eqref{eq:fourpath} include the delay-dependent phase and are estimated by least squares for a given velocity $\tilde v$. We first set $\tilde v=\widehat v_k^{(0)}$ and refine it in Section~\ref{sec:iqiEstimation}-D. The responses are collected as
\begin{equation}
\mathbf V(\tilde v)=\left[\mathbf d(\tilde v),\mathbf d^*(\tilde v),\mathbf 1_M\right],
\label{eq:calTemporalMatrix}
\end{equation}
with $\mathbf d(\tilde v)=[d_0(\tilde v),\ldots,d_{M-1}(\tilde v)]\Tt$ and $d_m(\tilde v)=e^{j4\pi f_{\rm c}mT_{\rm sym}\tilde v/c}$. The first two columns are the Doppler responses corresponding to radial velocities $+\tilde v$ and $-\tilde v$, and the last column models the zero-Doppler return $H_0[n]$. It is included only to prevent zero-Doppler energy from biasing the four target-related coefficient estimates. At zero velocity, $\mathbf d(\tilde v)=\mathbf d^*(\tilde v)=\mathbf 1_M$ and the three columns become identical, which the target motion prevents. If other moving targets are detected, their Doppler responses can be added to $\mathbf V(\tilde v)$ as further columns so that their echoes are separated as well.

With $\mathbf y_{k,n}$, $\mathbf x_n$, and $\mathbf x_{-n}^*$ collecting $Y_m[n]$, $X_m[n]$, and $X_m^*[-n]$ over the $M$ symbols, let us define
\begin{equation}
\mathbf A_n(\tilde v)=\left[\operatorname{diag}(\mathbf x_n)\mathbf V(\tilde v),\;
\operatorname{diag}(\mathbf x_{-n}^{*})\mathbf V(\tilde v)\right]
\label{eq:design}
\end{equation}
and the coefficient vector
\begin{equation}
\bm\theta_{k,n}=\bigl[c_{1,k}[n],c_{4,k}[n],c_{5,k}[n],c_{2,k}[n],c_{3,k}[n],c_{6,k}[n]\bigr]\Tt,
\label{eq:calCoefficientVector}
\end{equation}
where $c_{5,k}[n]$ and $c_{6,k}[n]$ collect the four paths of Table~\ref{tab:fourPaths} for the zero-Doppler return $H_0[n]$ on the direct and mirror symbols $X_m[n]$ and $X_m^*[-n]$, respectively. The samples satisfy
\begin{equation}
\mathbf y_{k,n}=\mathbf A_n(v_k)\bm\theta_{k,n}+\mathbf e_{k,n},
\label{eq:calRegression}
\end{equation}
with $\mathbf e_{k,n}$ the output noise in \eqref{eq:rxoutputnoise} and any remaining return. When $\mathbf A_n(\tilde v)$ has full column rank, the least-squares estimate is given by
\begin{equation}
\widehat{\bm\theta}_{k,n}(\tilde v)=\mathbf A_n^{\dagger}(\tilde v)\mathbf y_{k,n},
\label{eq:calLS}
\end{equation}
where $\mathbf A_n^{\dagger}=(\mathbf A_n^{\rm H}\mathbf A_n)^{-1}\mathbf A_n^{\rm H}$. Accordingly, we can estimate the coefficient vector \eqref{eq:calCoefficientVector} at the initial velocity estimate of the moving target and exploit it to extract the TX and RX IQI coefficients.

\subsection{Extraction of the TX and RX IQI Coefficients}

Each estimated coefficient in \eqref{eq:calLS} still contains the unknown target response. Nevertheless, it is important to note that coefficients that share the same target response can be divided so that the common factor cancels. The TX IQI coefficient follows from $c_{2,k}[n]$ and $c_{1,k}[n]$, which contain the same target response and RX direct response:
\begin{equation}
\frac{c_{2,k}[n]}{c_{1,k}[n]}
=\frac{\alpha_{\rm RX}[n]\beta_{\rm TX}[n]H_k[n]}
{\alpha_{\rm RX}[n]\alpha_{\rm TX}[n]H_k[n]}
=\frac{\beta_{\rm TX}[n]}{\alpha_{\rm TX}[n]}
=\kappa_{\rm TX}[n].
\label{eq:calTxRatio}
\end{equation}
The RX IQI coefficient follows by comparing $c_{3,k}[n]$ with the conjugate of the desired coefficient on the mirror subcarrier:
\begin{equation}
\frac{c_{3,k}[n]}{c_{1,k}^*[-n]}
=\frac{\beta_{\rm RX}[n]\alpha_{\rm TX}^*[-n]H_k^*[-n]}
{\alpha_{\rm RX}^*[-n]\alpha_{\rm TX}^*[-n]H_k^*[-n]}
=\frac{\beta_{\rm RX}[n]}{\alpha_{\rm RX}^*[-n]}
=\kappa_{\rm RX}[n].
\label{eq:calRxRatio}
\end{equation}
The target amplitude and delay thus cancel exactly, leaving only the two IQI coefficients required for compensation. Based on \eqref{eq:calLS}, the per-subcarrier quotient estimates are
\begin{equation}
\check\kappa_{\rm TX}[n]
=\frac{\widehat c_{2,k}[n]}{\widehat c_{1,k}[n]},
\qquad
\check\kappa_{\rm RX}[n]
=\frac{\widehat c_{3,k}[n]}{\widehat c_{1,k}^*[-n]}.
\label{eq:calRatioEstimates}
\end{equation}
These quotients cancel the target response algebraically, but their accuracy still depends on the random data payload, the target velocity, and the residual. After velocity refinement, the estimates are recomputed, and the coefficient-error covariances are used for weighted estimation across subcarriers.

\subsection{Estimation Error Variances}

The quotients in \eqref{eq:calRatioEstimates} are obtained on each subcarrier separately, and their accuracy varies across the band. We therefore estimate the IQI coefficients over the band by weighted least squares, in which each subcarrier is weighted by the inverse error variance of its relations in \eqref{eq:relTX} and \eqref{eq:relRX}. Less accurate subcarriers thus receive smaller weights. This subsection derives these variances from the least-squares estimate in \eqref{eq:calLS}. For the current velocity estimate $\tilde v$, let
$\widehat{\mathbf e}_{k,n}=\mathbf y_{k,n}
-\mathbf A_n(\tilde v)\widehat{\bm\theta}_{k,n}(\tilde v)$ be the residual after coefficient estimation. We model $\mathbf e_{k,n}$ in \eqref{eq:calRegression} as zero mean and temporally white with $\mathbb E\{\mathbf e_{k,n}\mathbf e_{k,n}^{\rm H}\}=\sigma_{\rm res}^2[n]\mathbf I_M$, where $\sigma_{\rm res}^2[n]$ is the common variance of its $M$ entries. The output noise in \eqref{eq:rxoutputnoise} satisfies this model with $\sigma_{\rm res}^2[n]=\sigma_{\rm RX}^2[n]$ in \eqref{eq:multiFloor}, since $Z_m[n]$ is independent across OFDM symbols.

\begin{lemma}
\label{lem:lsCovariance}
For $\tilde v=v_k$ and $M>6$, the estimate $\widehat{\bm\theta}_{k,n}(v_k)$ in \eqref{eq:calLS} is unbiased with error covariance
\begin{equation}
\bm\Sigma_n=\sigma_{\rm res}^2[n]
\left(\mathbf A_n^{\rm H}(v_k)\mathbf A_n(v_k)\right)^{-1},
\label{eq:calLSCovariance}
\end{equation}
and $\widehat\sigma_{\rm res}^2[n]=\|\widehat{\mathbf e}_{k,n}\|_2^2/(M-6)$ is an unbiased estimate of $\sigma_{\rm res}^2[n]$.
\end{lemma}
\begin{IEEEproof}
By \eqref{eq:calRegression} and \eqref{eq:calLS}, the coefficient error $\mathbf A_n^{\dagger}\mathbf e_{k,n}$ has zero mean and covariance $\sigma_{\rm res}^2[n]\mathbf A_n^{\dagger}(\mathbf A_n^{\dagger})^{\rm H}=\bm\Sigma_n$. The residual $\widehat{\mathbf e}_{k,n}=(\mathbf I_M-\mathbf A_n\mathbf A_n^{\dagger})\mathbf e_{k,n}$ is the projection of $\mathbf e_{k,n}$ onto an $(M-6)$-dimensional subspace, so $\mathbb E\{\|\widehat{\mathbf e}_{k,n}\|_2^2\}=(M-6)\sigma_{\rm res}^2[n]$.
\end{IEEEproof}

Replacing $\sigma_{\rm res}^2[n]$ and $v_k$ in \eqref{eq:calLSCovariance} by $\widehat\sigma_{\rm res}^2[n]$ and the current velocity estimate $\tilde v$ gives the covariance estimate $\widehat{\bm\Sigma}_n$. Entries of $\widehat{\bm\Sigma}_n$ and of $(\mathbf A_n^{\rm H}\mathbf A_n)^{-1}$ are indexed by the coefficients in \eqref{eq:calCoefficientVector} without the target index. For example, $[\widehat{\bm\Sigma}_n]_{c_2,c_1}$ is the covariance between $\widehat c_{2,k}[n]$ and $\widehat c_{1,k}[n]$.

Inserting the estimated coefficients into \eqref{eq:relTX} and \eqref{eq:relRX} leaves the relation errors $\widehat c_{2,k}[n]-\kappa_{\rm TX}[n]\widehat c_{1,k}[n]$ and $\widehat c_{3,k}[n]-\kappa_{\rm RX}[n]\widehat c_{1,k}^*[-n]$. Lemma~\ref{lem:relationVariances} estimates their variances, which set the weights.

\begin{lemma}
\label{lem:relationVariances}
When $\tilde v=v_k$ and the residual is temporally white across the mirror pair, the two relation-error variances are estimated as
\begin{equation}
\begin{aligned}
\widehat\eta_{\rm TX}^2[n]
&=[\widehat{\bm\Sigma}_n]_{c_2,c_2}
+|\check\kappa_{\rm TX}[n]|^2
[\widehat{\bm\Sigma}_n]_{c_1,c_1}\\
&\quad-2\operatorname{Re}\{
\check\kappa_{\rm TX}^{*}[n]
[\widehat{\bm\Sigma}_n]_{c_2,c_1}\},\\
\widehat\eta_{\rm RX}^2[n]
&=[\widehat{\bm\Sigma}_n]_{c_3,c_3}
+|\check\kappa_{\rm RX}[n]|^2
[\widehat{\bm\Sigma}_{-n}]_{c_1,c_1}\\
&\quad-2\operatorname{Re}\{
\check\kappa_{\rm RX}^{*}[n]\widehat\chi[n]\},
\end{aligned}
\label{eq:calRelationVariances}
\end{equation}
where the covariance between $\widehat c_{3,k}[n]$ and $\widehat c_{1,k}^*[-n]$ is
\begin{equation}
\widehat\chi[n]
=\frac{\widehat{\mathbf e}_{k,n}\Tt\widehat{\mathbf e}_{k,-n}}{M-6}
\left[
\left(\mathbf A_n^{\rm H}(\tilde v)\mathbf A_n(\tilde v)\right)^{-1}
\right]_{c_3,c_3}.
\label{eq:calMirrorCovariance}
\end{equation}
\end{lemma}
\begin{IEEEproof}
See Appendix~\ref{app:ratios}.
\end{IEEEproof}
The TX variance follows from $\widehat{\bm\Sigma}_n$ alone. Since the RX relation mixes a subcarrier with its mirror, its variance also needs $\widehat{\bm\Sigma}_{-n}$ and the cross term $\widehat\chi[n]$. RX IQI makes this cross term nonzero, and Lemma~\ref{lem:relationVariances} obtains it by propagating the complementary correlation $\widehat{\mathbf e}_{k,n}\Tt\widehat{\mathbf e}_{k,-n}/(M-6)$ through the pseudo-inverses. The reliability of each per-subcarrier quotient thus follows in closed form from quantities the estimator has already computed. At an estimated velocity, these expressions provide approximate variances for the weights in \eqref{eq:calFrequencyWLS}.

The covariance in \eqref{eq:calLSCovariance} depends on the target velocity through $\mathbf V(v_k)$ in $\mathbf A_n(v_k)$. The following proposition quantifies this dependence.

\begin{proposition}
\label{prop:velocity}
Averaged over the random data payload, the error variances of the entries $\widehat c_{1,k}[n]$, $\widehat c_{2,k}[n]$, and $\widehat c_{3,k}[n]$ of $\widehat{\bm\theta}_{k,n}(v_k)$ are at least
\begin{equation}
\sigma_{\rm res}^2[n]\Bigl[\bigl(\mathbf V^{\rm H}(v_k)\mathbf V(v_k)\bigr)^{-1}\Bigr]_{1,1}\geq\frac{\sigma_{\rm res}^2[n]}{M}.
\label{eq:velocityBound}
\end{equation}
\end{proposition}
\begin{IEEEproof}
See Appendix~\ref{app:velocity}.
\end{IEEEproof}

Let \(\Delta v=c/(2f_{\rm c}MT_{\mathrm{sym}})\) denote the velocity spacing between adjacent Doppler bins. At \(|v_k|=\Delta v\), the three Doppler responses in \(\mathbf V(v_k)\) are mutually orthogonal, and the lower bound in \eqref{eq:velocityBound} reaches its minimum value of \(\sigma_{\mathrm{res}}^2[n]/M\). Once these responses are sufficiently separated, increasing the target velocity does not lower the bound further. As \(v_k\) approaches zero, however, the responses become difficult to separate and the bound diverges. We therefore select a moving target with \(|v_k|\geq\Delta v\) to avoid poor estimation accuracy near zero Doppler.

\subsection{Velocity Refinement and Polynomial IQI Modeling}

The coarse radial velocity $\widehat v_k^{(0)}$ lies on the velocity grid obtained from the Doppler FFT and biases the quotients in \eqref{eq:calRatioEstimates}. Let
\begin{equation}
\bm\Pi_n^\perp(\tilde v)=\mathbf I_M-\mathbf A_n(\tilde v)\mathbf A_n^{\dagger}(\tilde v)
\label{eq:calResidualProjection}
\end{equation}
denote the residual projector, and let $\widehat\sigma_{{\rm res},0}^{2}[n]$ denote the residual variance of \eqref{eq:calLS} at $\widehat v_k^{(0)}$. The velocity estimate is then refined within half a velocity-bin spacing of the coarse estimate as
\begin{equation}
\widehat v_k=\underset{|\tilde v-\widehat v_k^{(0)}|\leq c/(4f_{\rm c}MT_{\rm sym})}{\arg\min}
\sum\limits_{\substack{n=-N/2}}^{N/2}\frac{\|\bm\Pi_n^\perp(\tilde v)\mathbf y_{k,n}\|_2^2}
{\widehat\sigma_{{\rm res},0}^{2}[n]}.
\label{eq:calRefinedDoppler}
\end{equation}
The condition $|v_k|\geq\Delta v$ excludes zero velocity from this interval. The columns of $\mathbf V(\tilde v)$ therefore remain distinct during the search. The coefficients in \eqref{eq:calLS} and the relation-error variances in \eqref{eq:calRelationVariances} are then recomputed at $\widehat v_k$ for the weighted estimation in \eqref{eq:calFrequencyWLS}.

We now estimate the frequency-selective IQI coefficients $\kappa_i[n]$, $i\in\{{\rm TX},{\rm RX}\}$, over the whole band. The I/Q mismatch of each chain is described by short impulse responses \cite{anttila2008frequency,anttila2008circularity}, so the IQI coefficients vary smoothly over the occupied band. We therefore approximate each by a polynomial in the normalized subcarrier frequency $\xi_n=f_n/\max_n|f_n|$. Let $L$ denote the number of coefficients of a degree-$(L-1)$ polynomial, chosen with $L\ll N$. With the basis vector $\bm\phi_n=[1,\xi_n,\ldots,\xi_n^{L-1}]\Tt$, the model is
\begin{equation}
\kappa_i[n]=\bm\phi_n\Tt\bm\psi_i,
\label{eq:calSmoothModel}
\end{equation}
where $\bm\psi_i\in\mathbb C^{L}$ collects the $L$ polynomial coefficients of chain $i$. All $N$ subcarriers thus contribute to only $L$ unknowns per chain, which averages out the noise of the individual subcarriers. Substituting the estimated coefficients and \eqref{eq:calSmoothModel} into \eqref{eq:relTX} and \eqref{eq:relRX} gives $N$ linear equations in the $L$ unknowns $\bm\psi_i$, written as $\mathbf u_i\approx\mathbf B_i\bm\psi_i$ with
\begin{equation}
\begin{aligned}
\mathbf u_{\rm TX}&=\bigl[\widehat c_{2,k}[n]\bigr]_{n}, &
\mathbf B_{\rm TX}&=\bigl[\widehat c_{1,k}[n]\bm\phi_n\Tt\bigr]_{n},\\
\mathbf u_{\rm RX}&=\bigl[\widehat c_{3,k}[n]\bigr]_{n}, &
\mathbf B_{\rm RX}&=\bigl[\widehat c_{1,k}^*[-n]\bm\phi_n\Tt\bigr]_{n},
\end{aligned}
\label{eq:calFrequencyRegression}
\end{equation}
where $[\cdot]_n$ stacks the entries or rows over $n=-N/2,\ldots,-1,1,\ldots,N/2$. Weighting each subcarrier by its inverse variance from \eqref{eq:calRelationVariances} through $\mathbf W_i=\operatorname{diag}\bigl(\widehat\eta_i^{-2}[-N/2],\allowbreak\ldots,\allowbreak\widehat\eta_i^{-2}[N/2]\bigr)$ gives
\begin{align}
\widehat{\bm\psi}_i&=\bigl(\mathbf B_i^{\rm H}\mathbf W_i\mathbf B_i\bigr)^{-1}\mathbf B_i^{\rm H}\mathbf W_i\mathbf u_i,
\label{eq:calFrequencyWLS}\\
\widehat\kappa_i[n]&=\bm\phi_n\Tt\widehat{\bm\psi}_i.
\label{eq:calFinalRatios}
\end{align}
Subcarriers with larger error variances thus receive smaller weights. The next section uses these estimates $\widehat\kappa_{\rm TX}[n]$ and $\widehat\kappa_{\rm RX}[n]$ to compensate the TX and RX IQI.

\section{Digital TX/RX IQI Compensation}
\label{sec:compensation}

Based on the estimated IQI coefficients $\widehat\kappa_{\rm TX}[n]$ and $\widehat\kappa_{\rm RX}[n]$, we now compensate the IQI digitally at both chains. We also characterize the residual interference and ghost caused by estimation errors.

\subsection{Compensation for TX and RX}

Since IQI couples each subcarrier only with its mirror, we compensate each mirror pair $(n,-n)$ jointly. For one representative index $n$ of each pair, define the coupling matrix and its estimated inverse for $i\in\{{\rm TX},{\rm RX}\}$ as
\begin{align}
\mathbf Q_i[n]&=\begin{bmatrix}1&\kappa_i[n]\\ \kappa_i^*[-n]&1\end{bmatrix},
\label{eq:compensationMatrices}\\
\widehat{\mathbf Q}_i^{-1}[n]&=\frac{1}{1-\widehat\kappa_i[n]\widehat\kappa_i^*[-n]}\begin{bmatrix}1&-\widehat\kappa_i[n]\\ -\widehat\kappa_i^*[-n]&1\end{bmatrix},
\label{eq:compensationInverse}
\end{align}
where $1-\widehat\kappa_i[n]\widehat\kappa_i^*[-n]\neq0$. Here, $\mathbf Q_i[n]$ is the normalized coupling matrix of chain $i$, and $\widehat{\mathbf Q}_i[n]$ is the same matrix built from the estimated IQI coefficients.

Let $\mathbf x_m[n]=[X_m[n],\allowbreak X_m^*[-n]]\Tt$, $\mathbf r_m[n]=[R_m[n],\allowbreak R_m^*[-n]]\Tt$, and $\bm\Lambda_i[n]=\operatorname{diag}(\alpha_i[n],\allowbreak\alpha_i^*[-n])$. The transmitter applies digital predistortion to counteract TX IQI, and the receiver applies digital image cancellation to the received samples. The resulting compensated TX and RX signals are given by
\begin{align}
\mathbf x_m^{\rm c}[n]&=\bm\Lambda_{\rm TX}[n]\mathbf Q_{\rm TX}[n]\widehat{\mathbf Q}_{\rm TX}^{-1}[n]\mathbf x_m[n],
\label{eq:compensationApplication}\\
\mathbf y_m^{\rm c}[n]&=\widehat{\mathbf Q}_{\rm RX}^{-1}[n]\mathbf Q_{\rm RX}[n]\bm\Lambda_{\rm RX}[n]\mathbf r_m[n].
\label{eq:compensationApplicationRX}
\end{align}
With exact estimates, both products reduce to $\bm\Lambda_i[n]$, and a single real gain common to all subcarriers restores the original average transmit power. Since the IQI coefficients describe the transceiver hardware, not the target used to estimate them, the compensation applies to all symbols, targets, and clutter. The TX compensation is applied before transmission, and therefore it also removes the TX image from the downlink data and improves the communication performance. The RX compensation is applied to the digitized sensing frame.

\subsection{Residual Range-Doppler Artifacts}

When $\widehat\kappa_i[n]$ differs from $\kappa_i[n]$, the compensated chains still produce a residual conjugate image. We therefore quantify this image to evaluate the sensing performance after compensation. In \eqref{eq:compensationApplication} and \eqref{eq:compensationApplicationRX}, each mirror pair passes through the true coupling matrix $\mathbf Q_i[n]$ and the estimated inverse $\widehat{\mathbf Q}_i^{-1}[n]$. Their product has the same form as $\mathbf Q_i[n]$ up to a diagonal scaling. Each compensated chain thus keeps the IQI form of \eqref{eq:txiqi} and \eqref{eq:rxiqi} with a residual IQI coefficient, which the following lemma gives together with its effect on the range-Doppler output.

\begin{lemma}
\label{lem:residualArtifacts}
The compensated TX and RX signals in \eqref{eq:compensationApplication} and \eqref{eq:compensationApplicationRX} have the residual IQI coefficients
\begin{equation}
\kappa_{i,\rm res}[n]
=
\frac{\kappa_i[n]-\widehat\kappa_i[n]}
{1-\kappa_i[n]\widehat\kappa_i^*[-n]},
\qquad i\in\{{\rm TX},{\rm RX}\},
\label{eq:residualLeakage}
\end{equation}
when the denominators are nonzero. The compensated transceiver follows the TX and RX IQI models in \eqref{eq:txiqi} and \eqref{eq:rxiqi} with the IQI coefficients $\kappa_{i,\rm res}[n]$ and with direct responses scaled by diagonal factors. Proposition~\ref{prop:modulationFloor} therefore holds after compensation, with $c_{\ell,k}[n]$ and $\sigma_{\rm RX}^2[n]$ evaluated for the compensated responses, and the power of the ghost coefficient relative to the target coefficient in \eqref{eq:oppositeDopplerPower} holds with $\kappa_i[n]$ replaced by $\kappa_{i,\rm res}[n]$. The power of the ghost target relative to the main target peak thus scales with
\begin{equation}
G_{\rm res}[n]=|\kappa_{\rm RX,res}[n]|^2|\kappa_{\rm TX,res}[-n]|^2.
\label{eq:residualGhost}
\end{equation}
\end{lemma}
\begin{IEEEproof}
See Appendix~\ref{app:compensation}.
\end{IEEEproof}
By Lemma~\ref{lem:residualArtifacts}, the compensation lowers the IQI-induced interference and the ghost to levels set by the residual coefficients. By the relations in \eqref{eq:relTX} and \eqref{eq:relRX}, the image coefficients become $c_{2,k}[n]=\kappa_{\rm TX,res}[n]c_{1,k}[n]$ and $c_{3,k}[n]=\kappa_{\rm RX,res}[n]c_{1,k}^*[-n]$, which lowers $b_m[n]$ in \eqref{eq:bterm} and thus $\mathcal F(\tau_k)$ in \eqref{eq:multiFloor}. Since $\kappa_{i,\rm res}[n]$ vanishes as $\widehat\kappa_i[n]$ approaches $\kappa_i[n]$, accurate estimates suppress both artifacts.

\section{Numerical Simulations} \label{Sec::4}
\label{sec:results}
In this section, we evaluate the proposed IQI estimation and compensation through numerical simulations. We consider a CP-OFDM system with $N=512$ subcarriers over a $100$~MHz bandwidth at $77$~GHz, a CP of $0.64\,\mu$s giving $T_{\rm sym}=5.76\,\mu$s, and frames of $M=512$ independent, unit-power Gray-coded 16-QAM symbols per subcarrier. Unless otherwise stated, the TX/RX responses are frequency dependent with band-average IRRs of $20/18$~dB, evaluated as $-10\log_{10}(N^{-1}\sum_{n=-N/2,\,n\neq0}^{N/2}|\kappa_i[n]|^2)$, and the estimator uses a polynomial with $L=8$ coefficients. The input SNR of a target is its echo power relative to the receiver noise power per subcarrier and symbol. We compare the proposed joint compensation with RX-only and TX-only compensation, uncompensated IQI, and ideal hardware.

\subsection{Sensing Performance}

\begin{figure}[t!]
\centering
\includegraphics[width=\columnwidth]{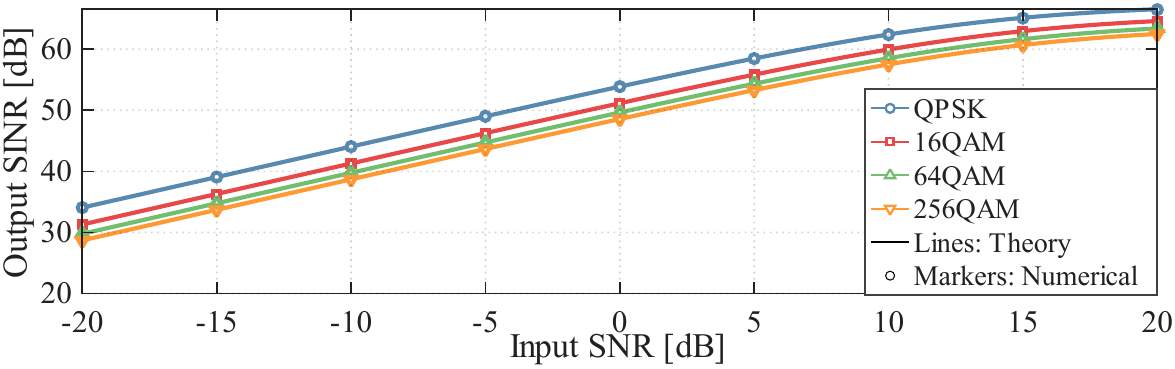}
\caption{Output SINR of $K_1$ versus its input SNR for different modulation schemes under TX/RX IQI.}
\label{fig:propValidation}
\end{figure}

\begin{figure}[t!]
  \centering
  \subfigure{%
    \includegraphics[width=0.24\textwidth]{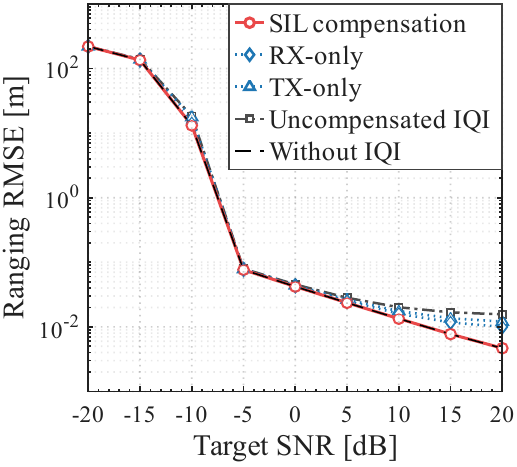}%
    \label{fig:rangeRmse}%
  }\hfill%
  \subfigure{%
    \includegraphics[width=0.24\textwidth]{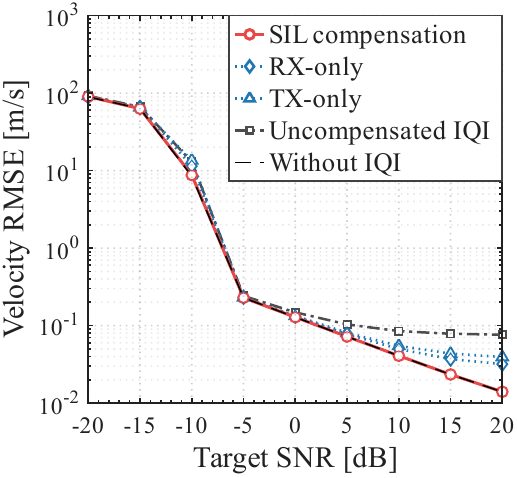}%
    \label{fig:velocityRmse}%
  }
  \caption{Estimation root-mean-square error (RMSE) of $K_5$ versus target input SNR: (a) Ranging RMSE and (b) velocity RMSE.}
  \label{fig:sensingRmse}
\end{figure}

We first evaluate the sensing performance in a five-target scene. Targets $K_1$--$K_5$ are placed at $27$, $13$, $86$, $60$, and $27.6$~m with radial velocities $6.6$, $0$, $0$, $3.4$, and $-5.3$~m/s and input SNRs of $30$, $15$, $2$, $-5$, and $-18$~dB, respectively. The IQI coefficients are estimated from the echo of $K_1$ at an input SNR of $10$~dB unless otherwise specified. Without compensation, the ghost of $K_1$ appears $48$~dB below the peak of $K_1$, close to the weak target $K_5$.

Fig.~\ref{fig:propValidation} shows the output SINR of $K_1$ under TX/RX IQI versus its input SNR for QPSK, 16-QAM, 64-QAM, and 256-QAM. The numerical results closely match \eqref{eq:multiFloor}, validating Proposition~\ref{prop:modulationFloor}. As predicted, larger $\nu_{-2}$ increases the image-interference and RF-enhanced noise powers, resulting in a lower output SINR.

Next, Figs.~\ref{fig:rangeRmse} and \ref{fig:velocityRmse} evaluate range and velocity estimation in a separated five-target scene. All targets have equal input SNR, swept from $-20$ to $20$~dB in $5$-dB steps, and the RMSE of $K_5$ is reported. Range and velocity are estimated by applying the matrix-pencil method with $K=5$ to the RF-processed symbols \cite{sarkar1995using}. Above the transition between $-10$ and $-5$~dB, the proposed method closely follows the ideal-hardware curves. At $20$~dB, joint compensation reduces the ranging RMSE from approximately $1.6\times10^{-2}$ to $4.7\times10^{-3}$~m and the velocity RMSE from $7.6\times10^{-2}$ to $1.4\times10^{-2}$~m/s. The remaining IQI limits the high-SNR performance of uncompensated and single-chain compensation. Correcting both chains reduces this limitation, with a clear improvement in both range and velocity estimation.

\begin{figure}[t!]
\centering
\includegraphics[width=\columnwidth]{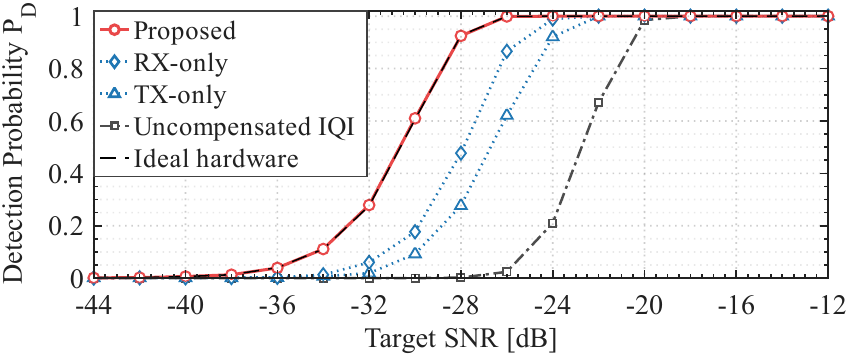}
\caption{Detection probability of $K_5$ versus its input SNR.}
\label{fig:detectionProbability}
\end{figure}

\begin{figure}[t!]
  \centering
  \subfigure[]{%
    \includegraphics[width=0.48\columnwidth]{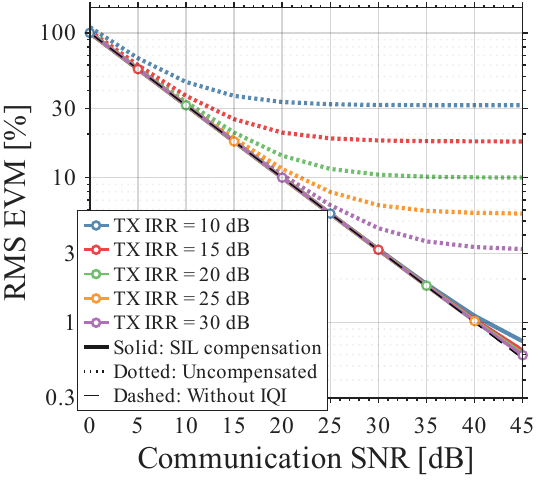}%
  }\hfill
  \subfigure[]{%
    \includegraphics[width=0.48\columnwidth]{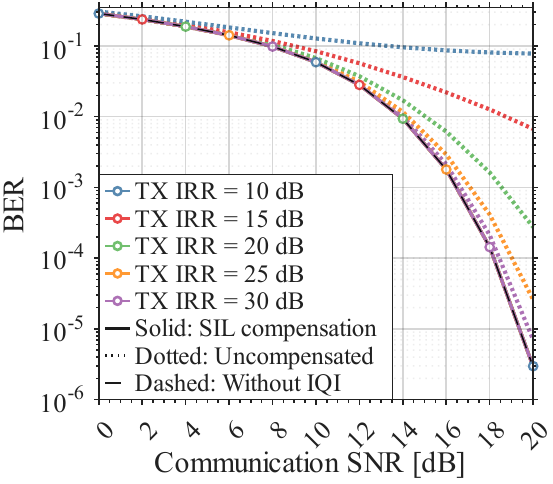}%
  }
  \caption{Communication performance versus symbol SNR: (a) RMS EVM and (b) uncoded Gray-coded 16-QAM BER.}
  \label{fig:downlinkSnr}
\end{figure}

Fig.~\ref{fig:detectionProbability} shows the detection performance of the weak target $K_5$ in the five-target scene with the input SNRs of $K_1$--$K_4$ set to $20$, $5$, $-8$, and $-15$~dB. Detection uses cell-averaging constant-false-alarm-rate (CA-CFAR) processing at the known target cell with a false-alarm probability of $10^{-4}$ in all methods. Joint compensation reaches a detection probability of $0.93$ at $-28$~dB and approaches unity near $-26$~dB, about $6$~dB below the uncompensated case. Suppressing the ghost and the IQI-induced interference thus improves the detectability of a weak reflector near the ghost of a strong target.

\subsection{Downlink Communication Performance}

The TX IQI compensator in \eqref{eq:compensationApplication} is obtained from the sensing echo alone, and therefore we next examine whether it also improves the downlink communication. The communication SNR is $E_s/N_0$, where $E_s$ is the average energy per QAM symbol and $N_0$ is the noise power spectral density. The TX IRR varies from $10$ to $30$~dB in $5$-dB steps. 

Fig.~\ref{fig:downlinkSnr}(a) shows that the uncompensated EVM saturates as the communication SNR increases, since the TX image persists after per-subcarrier equalization. The proposed TX compensation largely removes this limitation. For a TX IRR of $20$~dB, the EVM at a communication SNR of $45$~dB decreases from approximately $10\%$ to $0.61\%$, close to the ideal value of $0.56\%$. The uncompensated BER in Fig.~\ref{fig:downlinkSnr}(b) also saturates. At a communication SNR of $20$~dB and a TX IRR of $20$~dB, the proposed compensation reduces the BER from approximately $2.8\times10^{-4}$ to $2.9\times10^{-6}$, within $0.4\%$ of the ideal-hardware BER.

\begin{figure}[t!]
\centering
\includegraphics[width=0.9\columnwidth]{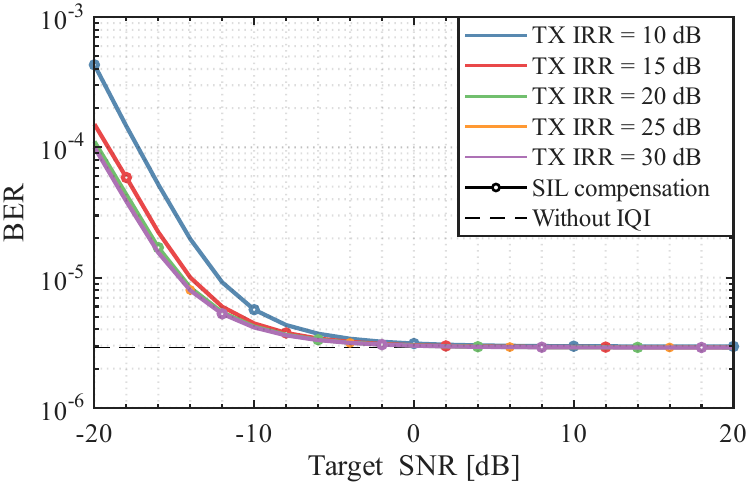}
\caption{Communication BER versus sensing target input SNR with the proposed SIL-IQI compensation.}
\label{fig:sensingSnrBer}
\end{figure}

Finally, Fig.~\ref{fig:sensingSnrBer} fixes the communication SNR at $20$~dB and varies the input SNR of the sensing target, which controls how accurately the IQI coefficients are estimated. At low sensing SNR, the estimation error leaves a residual TX image even when the original hardware has a high IRR. As the sensing SNR grows, the BER approaches the ideal value of $2.9\times10^{-6}$ and comes within $4\%$ of it at $0$~dB. A moderate sensing echo thus achieves near-ideal downlink BER across the tested TX IRR values.

\subsection{Highway Scenario}
\label{sec:carlaSionna}

\begin{figure}[t!]
\centering
\subfigure[]{%
    \includegraphics[width=0.8\columnwidth]{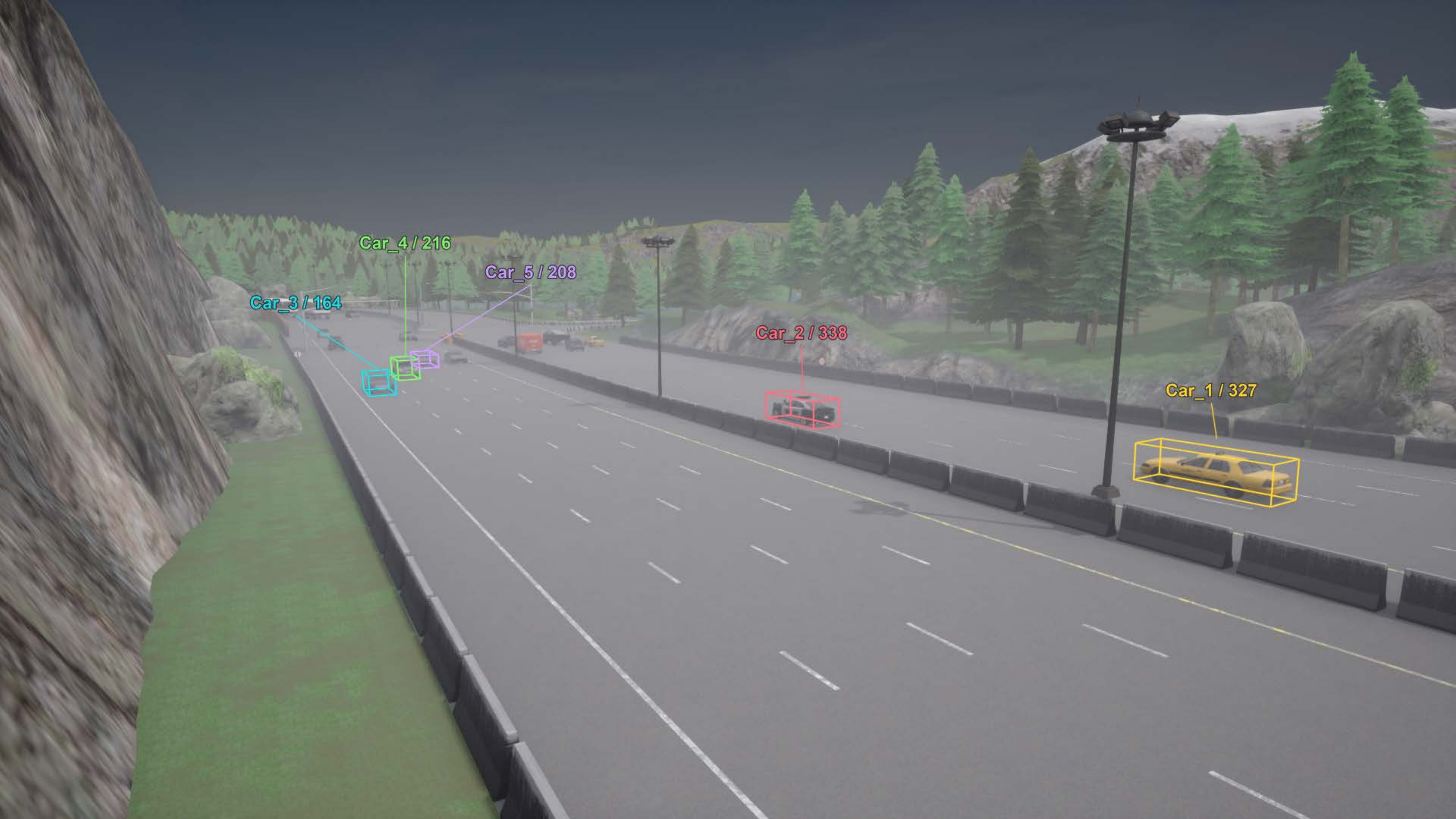}%
    \label{fig:town04Scene}%
}\\[2pt]
\subfigure[]{%
\resizebox{\columnwidth}{!}{%
\begin{tikzpicture}[>=stealth,scale=0.78,every node/.style={font=\small}]

\begin{scope}[x=0.063636cm,y=0.063636cm]
\begin{scope}[shift={(98,0)},xscale=-1]
  \fill[blue!6] (-6,6) rectangle (104,20);
  \draw[thick] (-6,6)--(104,6);
  \foreach \y in {9.5,13,16.5}
    \draw[gray!50,dashed,thin] (-6,\y)--(104,\y);
  \draw[thick] (-6,20)--(104,20);

  \fill[gray!20] (-6,20) rectangle (104,27);
  \draw[gray!60] (-6,20)--(104,20);
  \draw[gray!60] (-6,27)--(104,27);

  \fill[red!6] (-6,27) rectangle (104,41);
  \draw[thick] (-6,27)--(104,27);
  \foreach \y in {30.5,34,37.5}
    \draw[gray!50,dashed,thin] (-6,\y)--(104,\y);
  \draw[thick] (-6,41)--(104,41);

  \begin{scope}
    \clip (-6,-8) rectangle (104,44);
    \fill[yellow!25,opacity=0.45] (0,0)--(-7.5:95)
      arc[start angle=-7.5,end angle=67.5,radius=95]--cycle;
    \draw[yellow!60!black,dashed,thin]
      (0,0)--(67.5:95) (0,0)--(-7.5:95);
  \end{scope}
  \node[font=\scriptsize,yellow!50!black] at (77,44.5) {ISAC region};
  \node[font=\scriptsize,gray!70!black] at (60,23.5) {Median};

  \draw[->,blue!65,very thick] (18,10)--(5,10);
  \draw[->,red!65,very thick] (4,37.7)--(17,37.7);

  \fill[red!50,rounded corners=1pt]
    (13.6,30.84) rectangle (20.2,33.66);
  \draw[->,red!80,thick] (21.0,32.25)--(26.5,32.25);

  \fill[red!50,rounded corners=1pt]
    (37.07,27.34) rectangle (43.67,30.16);
  \draw[->,red!80,thick] (44.5,28.75)--(50.0,28.75);

  \fill[blue!50,rounded corners=1pt]
    (69.27,6.34) rectangle (75.87,9.16);
  \draw[->,blue!80,thick] (68.5,7.75)--(63.0,7.75);

  \fill[blue!50,rounded corners=1pt]
    (79.11,9.84) rectangle (85.71,12.66);
  \draw[->,blue!80,thick] (78.3,11.25)--(72.8,11.25);

  \fill[blue!50,rounded corners=1pt]
    (89.62,13.34) rectangle (96.22,16.16);
  \draw[->,blue!80,thick] (88.8,14.75)--(83.3,14.75);

  \fill[black] (0,0) circle (3.5pt);
  \draw[black,thick] (0,0) circle (5.5pt);
  \node[below,font=\small\bfseries] at (0,-3) {RSU};
  \draw[<->,thin] (-4,0)--(-4,6);
  \node[font=\scriptsize,anchor=west] at (-5,3) {$d=6$ m};
  \draw[dotted,gray,thick] (2,0)--(37,0);
  \draw[very thick,->,red!75!black] (1.2,0.7)--(30:39);
  \draw[<->,red!75!black,thin]
    (18,0) arc[start angle=0,end angle=30,radius=18];
  \node[font=\scriptsize,red!75!black] at (25,5.3) {$30^{\circ}$};
  \node[font=\scriptsize,rotate=-30,red!75!black,anchor=south]
    at (26,16) {Boresight};

\end{scope}

  \foreach \y/\lane in {7.75/1,11.25/2,14.75/3,18.25/4,28.75/5,32.25/6,35.75/7,39.25/8}
    \node[right,font=\tiny] at (106,\y) {L\lane};
\end{scope}

\begin{scope}[shift={(9.75,0.45)},scale=0.85]
  \draw[thick] (-0.8,0)--(1.5,0);
  \node[font=\scriptsize] at (0.35,-0.3) {road};
  \draw[thick] (0,0)--(0,2.4);
  \fill[black] (0,2.4) circle (2.5pt);
  \node[above,font=\scriptsize] at (0,2.55) {RSU};
  \draw[|<->|] (-0.45,0)--(-0.45,2.4);
  \node[left,font=\scriptsize] at (-0.45,1.2) {$h=8\,\mathrm{m}$};
  \draw[very thick,->,red!75!black]
    (0,2.4)--({2.0*sin(30)},{2.4-2.0*cos(30)});
  \draw[dotted,gray] (0,2.4)--(0,0);
  \draw[<->,thick] (0,1.4) arc (-90:-60:1.0);
  \node[font=\scriptsize] at (0.5,1.1) {};
\end{scope}

\end{tikzpicture}%
}%
\label{fig:town04Geometry}%
}
\caption{CARLA Town04 highway scenario. (a) Roadside RSU view. (b) Schematic of the roadside RSU installation. Colored boxes identify Car\_1--Car\_5, and the numbers following the slashes are the corresponding CARLA actor IDs.}
\label{fig:town04Rsu}
\end{figure}

To evaluate the SIL approach under multipath and clutter, the vehicle motion is simulated by CARLA~\cite{dosovitskiy2017carla, yang2026full}, and the sensing echoes are generated by NVIDIA Sionna RT~\cite{hoydis2023sionna} with specular and diffuse paths. Fig.~\ref{fig:town04Rsu}(a) shows the CARLA Town04 highway with four lanes in each direction and $200$ vehicles. Fig.~\ref{fig:town04Rsu}(b) shows the monostatic roadside unit (RSU) at a height of $8$~m and a lateral offset of $6$~m from the road edge, with its boresight at $30^{\circ}$ in azimuth. The OFDM and IQI parameters are the same as above, and a fixed link budget yields an input SNR of $10$~dB for a $1$-$\mathrm{m}^2$ scatterer at $50$~m along the boresight.

\begin{figure}[t!]
\centering
\subfigure[]{%
    \includegraphics[height=0.54\columnwidth]{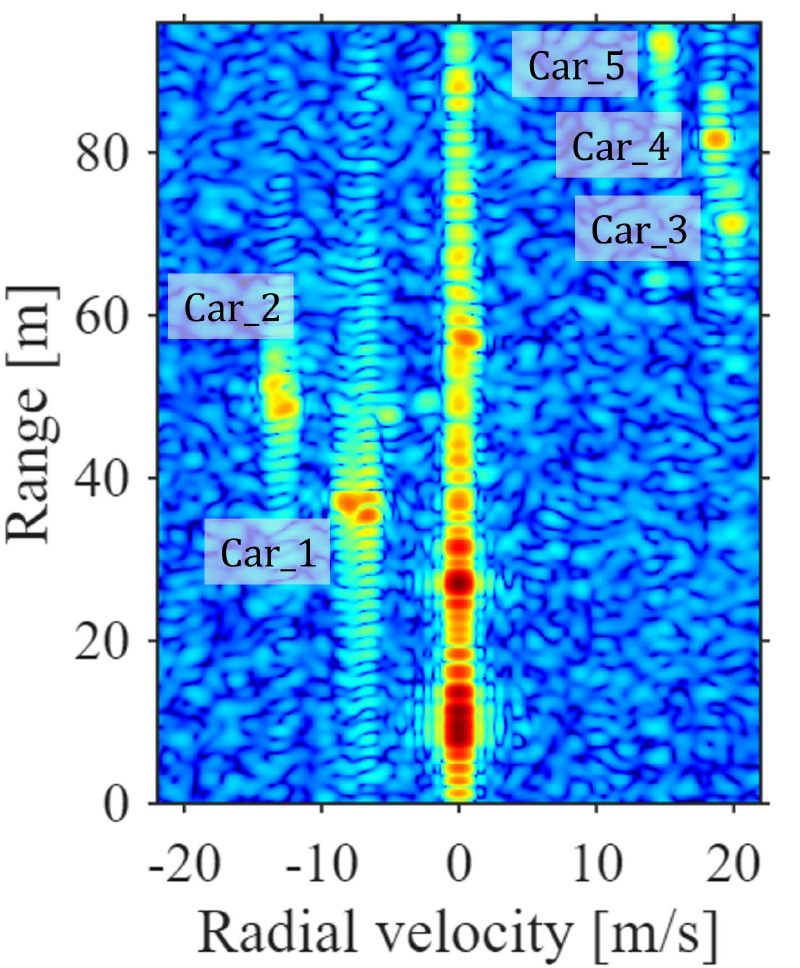}%
}\hfill
\subfigure[]{%
    \includegraphics[height=0.54\columnwidth]{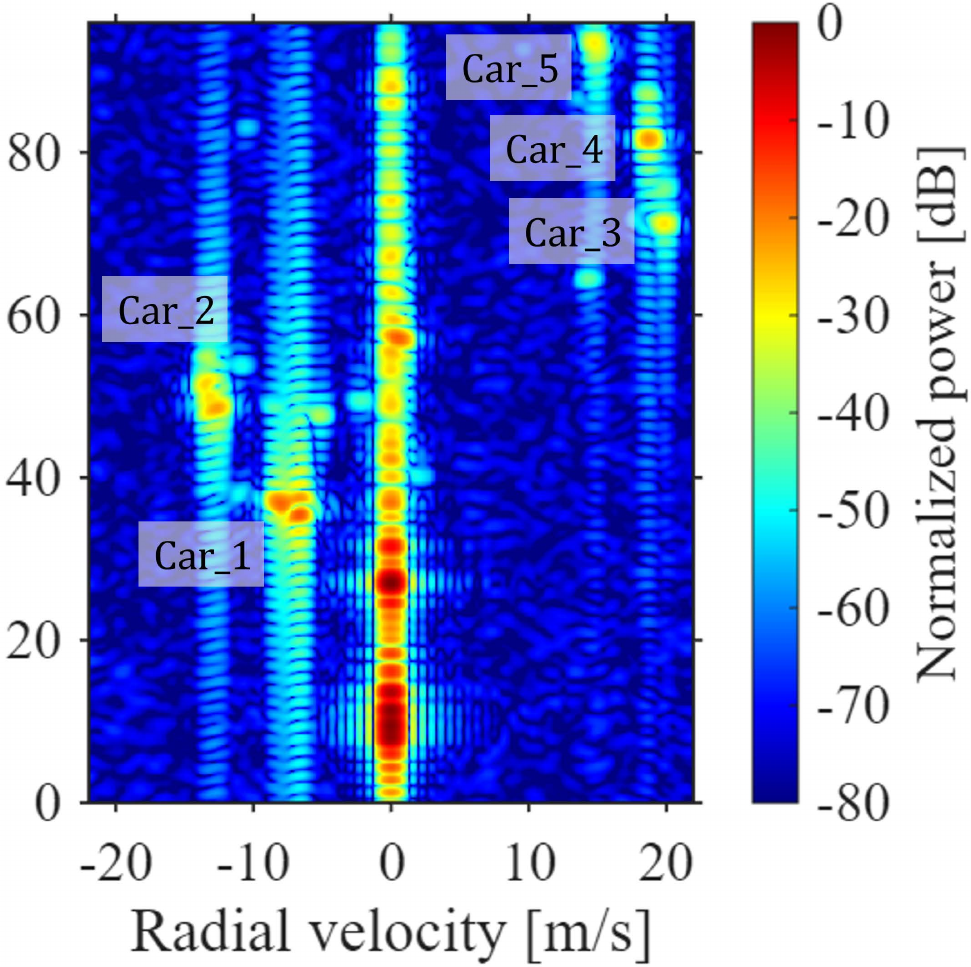}%
}
\caption{Range-Doppler maps of the CARLA--Sionna scene: (a) Uncompensated IQI and (b) proposed SIL compensation.}
\label{fig:town04Rd}
\end{figure}

\begin{figure}[t!]
\centering
\includegraphics[width=0.9\columnwidth]{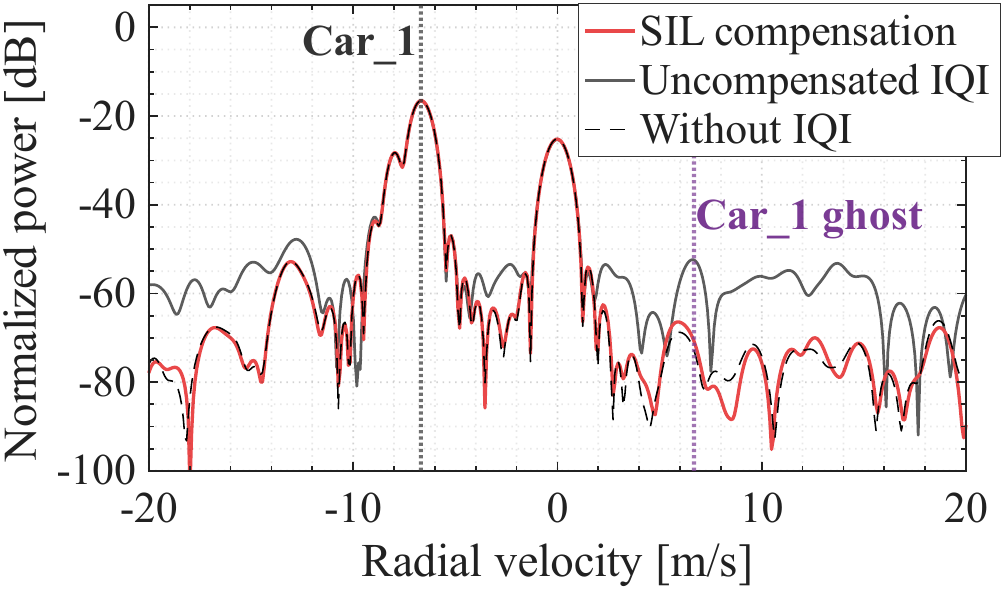}
\caption{Velocity profile of the range-Doppler map at the range of Car\_1.}
\label{fig:town04GhostCut}
\end{figure}

In Fig.~\ref{fig:town04Rd}, joint compensation with the coefficients estimated from the dominant moving vehicle suppresses the IQI-induced interference over the whole map while preserving the vehicle echoes and the stationary reflections. At the range of Car\_1 in Fig.~\ref{fig:town04GhostCut}, it lowers the ghost from $-52.4$ to $-70.7$~dB, close to the $-72.8$~dB of ideal hardware.

\begin{figure}[t!]
\centering
\subfigure[]{%
    \includegraphics[width=0.24\textwidth]{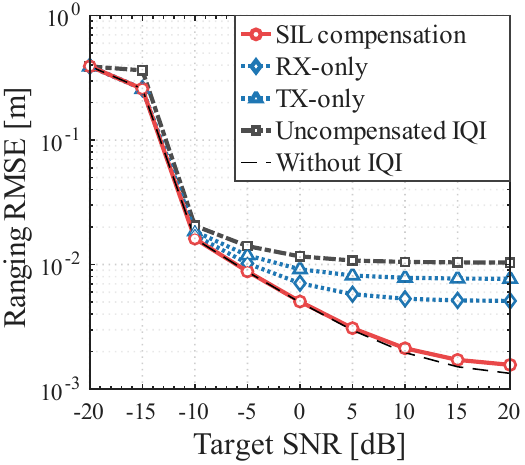}%
    \label{fig:town04RangeRmse}%
}\hfill%
\subfigure[]{%
    \includegraphics[width=0.24\textwidth]{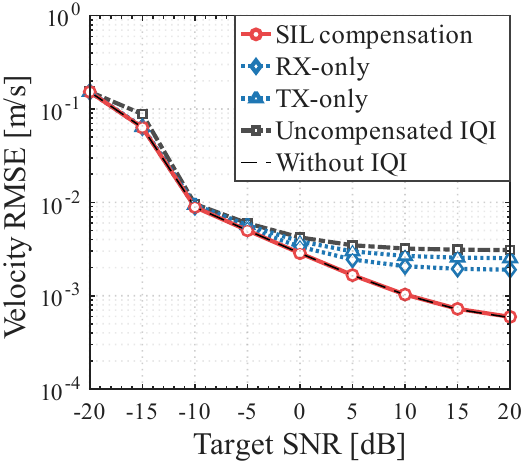}%
    \label{fig:town04VelocityRmse}%
}
\caption{Estimation RMSE of Car\_1 versus its input SNR in the CARLA--Sionna highway scene. The SNR is swept by scaling the transmit power, and the stationary clutter and multipath therefore scale with the vehicle echo. (a) Ranging RMSE. (b) Velocity RMSE.}
\label{fig:town04Rmse}
\end{figure}

In Fig.~\ref{fig:town04Rmse}, the range and velocity of Car\_1 are estimated from the RF range-Doppler response of the full frame. Above $-10$~dB, the ranging RMSEs of uncompensated IQI, TX-only, and RX-only compensation flatten at approximately $1.0\times10^{-2}$, $7.7\times10^{-3}$, and $5.1\times10^{-3}$~m. Joint compensation follows the ideal-hardware curves and reaches approximately $1.6\times10^{-3}$~m and $6\times10^{-4}$~m/s at $20$~dB. These floors come from the strong stationary reflections in this scene. Their TX and RX images spread over the range-Doppler map, and this IQI-induced interference grows with the transmit power together with the echo of Car\_1. The two images add in $\mathcal F(\tau_k)$ of \eqref{eq:multiFloor}, so compensating only one chain leaves the image of the other. RX-only compensation removes the stronger image, since the RX IRR of $18$~dB is lower than the TX IRR of $20$~dB. Joint compensation removes both images and therefore keeps improving with the SNR.

\section{Over-the-Air Experimental Validation}
\label{sec:ota}

In this section, we validate the proposed SIL IQI compensation through over-the-air experiments with a $60$-GHz OFDM-ISAC prototype.

\subsection{Prototype and Experimental Setup}

\begin{figure}[t!]
\centering
\includegraphics[width=\columnwidth]{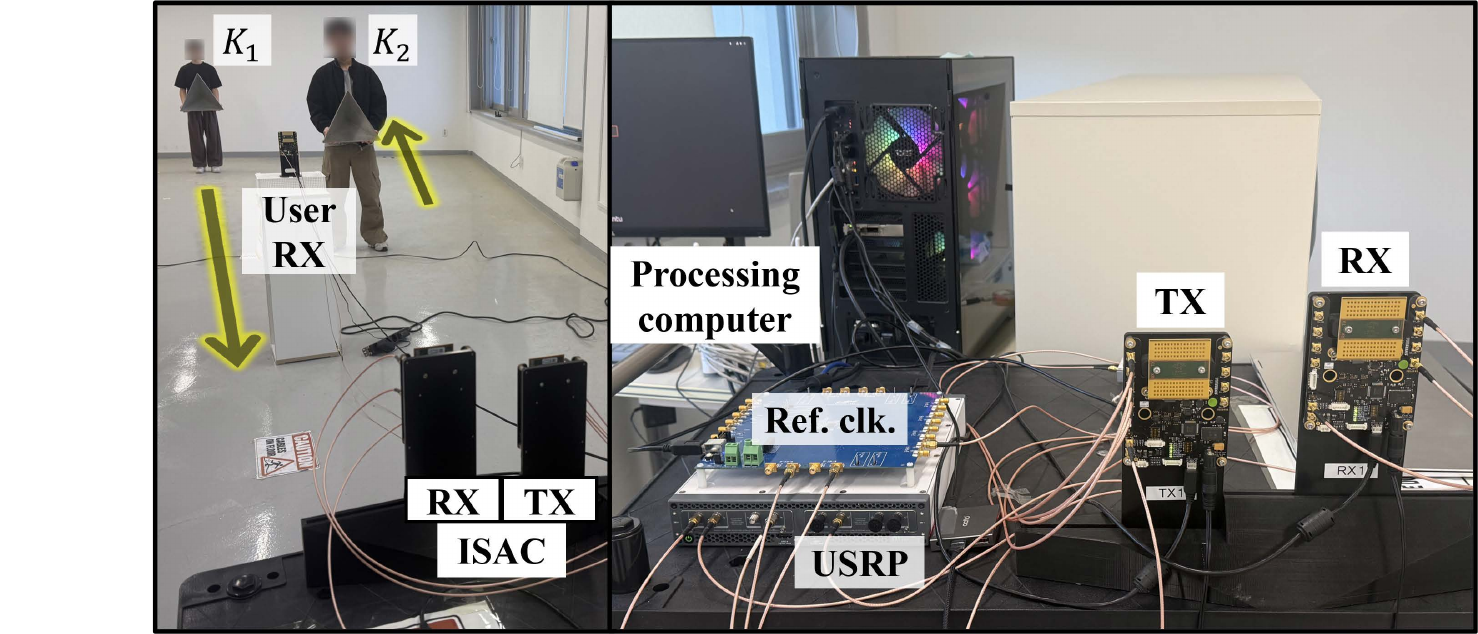}
\caption{Over-the-air measurement setup showing the indoor scene with $K_1$, $K_2$, and the user receiver alongside the prototype hardware.}
\label{fig:otaSetup}
\end{figure}

\begin{table}[t!]
\centering
\caption{Parameters of the Over-the-Air Experiments}
\label{tab:otaParameters}
\footnotesize
\renewcommand{\arraystretch}{1.1}
\setlength{\tabcolsep}{3pt}
\begin{tabular*}{\columnwidth}{@{\extracolsep{\fill}}lcl@{}}
\hline
\textbf{Parameter} & \textbf{Symbol} & \textbf{Value} \\
\hline
Carrier frequency       & $f_{\rm c}$            & $60.48$ GHz \\
Bandwidth               & $B$                    & $200$ MHz \\
Subcarriers             & $N$                    & $512$ \\
OFDM symbols/stream     & $M$                    & $512$ \\
Cyclic-prefix length    & $T_{\mathrm{cp}}$      & $0.32\,\mu\mathrm{s}$ \\
OFDM symbol duration    & $T_{\rm sym}$          & $2.88\,\mu\mathrm{s}$ \\
Sampling rate           & $f_{\rm s}$            & $250$ MHz \\
TX/RX IRR               & ---                    & $10/8$ dB \\
\hline
\end{tabular*}
\end{table}

Fig.~\ref{fig:otaSetup} shows the measurement setup. A USRP X410 software-defined radio drives three Sivers EVK06002 front ends at $60$~GHz, which serve as the ISAC transmitter, the sensing receiver, and the user receiver. The transmitter and the sensing receiver are placed side by side as a monostatic ISAC node. In the indoor scene, the user receiver stands at $3$~m in front of the node, while two persons, $K_1$ and $K_2$, carry trihedral corner reflectors toward and away from the node, respectively. To provide a known reference, we emulate frequency-dependent TX and RX IQI with band-average IRRs of $10/8$~dB, so that the IQI artifacts are clearly observable within the dynamic range of the prototype. The native IQI of the prototype is much weaker than the emulated IQI and is present in all cases, including the ideal-hardware reference. The TX IQI is applied to the frequency-domain symbols before the inverse FFT and is thus radiated, whereas the RX IQI is applied to the received subcarrier samples as in \eqref{eq:rxiqi}. Table~\ref{tab:otaParameters} lists the main parameters.

The experiment follows the loop in Fig.~\ref{Fig::1} in two stages. In the estimation stage, the transmit streams are uncompensated and carry QPSK, 16-QAM, 64-QAM, and 256-QAM symbols. In each frame, the proposed estimator uses the strongest moving echo if it exceeds the moving-region floor by at least $25$~dB. The Doppler responses of the other person are appended to \eqref{eq:calTemporalMatrix}. In the compensation stage, the estimates predistort subsequent frames through \eqref{eq:compensationApplication} and compensate the received echoes through \eqref{eq:compensationApplicationRX}. The streams use the same modulation schemes with uncompensated IQI, the proposed compensation, and ideal hardware without the IQI. A separate static capture without the persons repeats these cases for all four modulations.

\subsection{TX and RX IQI Estimation Accuracy}

\begin{figure}[t!]
\centering
\subfigure[]{%
    \includegraphics[width=0.48\columnwidth]{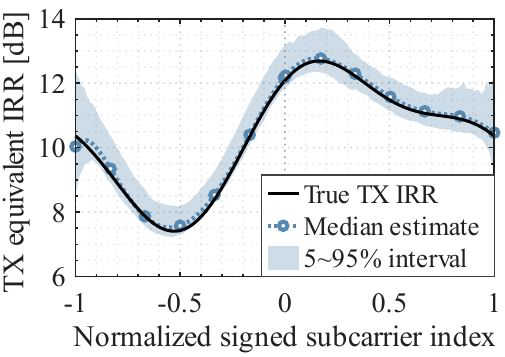}%
}\hfill
\subfigure[]{%
    \includegraphics[width=0.48\columnwidth]{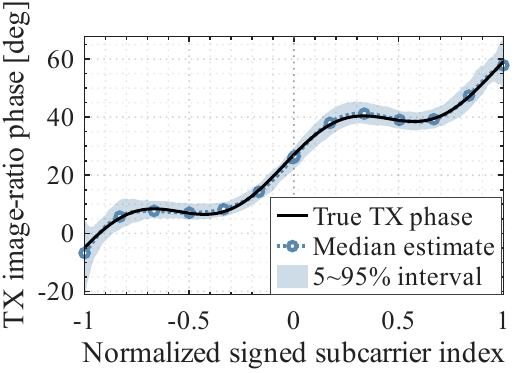}%
}\\
\subfigure[]{%
    \includegraphics[width=0.48\columnwidth]{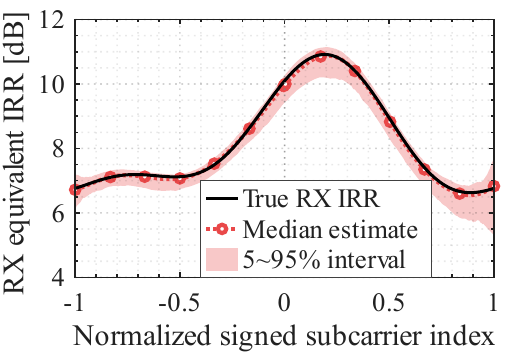}%
}\hfill
\subfigure[]{%
    \includegraphics[width=0.48\columnwidth]{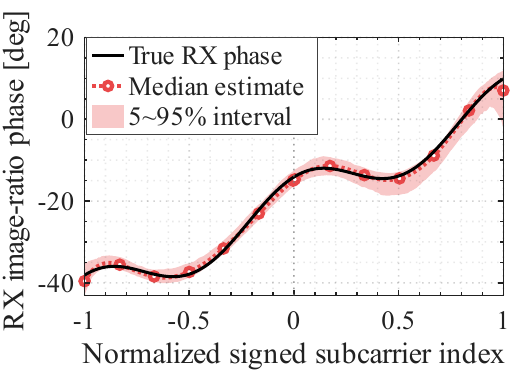}%
}
\caption{Frequency-dependent TX and RX IQI estimated from the over-the-air echoes.
(a) TX IRR. (b) Phase of $\kappa_{\rm TX}[n]$.
(c) RX IRR. (d) Phase of $\kappa_{\rm RX}[n]$.
The shaded regions span the 5th to 95th percentiles of the single-frame estimates on each subcarrier.}
\label{fig:otaIqi}
\end{figure}

Fig.~\ref{fig:otaIqi} compares the estimates with the emulated IQI responses, where the shaded regions show the 5--95\% intervals of the single-frame estimates. Although each echo comes from a moving person amid the zero-Doppler returns of the user receiver, the wall, and the direct TX-to-RX self-interference, the median estimates follow the frequency variation of both chains. Averaged across the occupied subcarriers, the absolute deviations of the median IRR profiles are approximately $0.10$~dB for TX and $0.05$~dB for RX. 

\subsection{Interference and Ghost Suppression}

\begin{figure}[t!]
\centering
\subfigure[]{%
    \includegraphics[height=0.54\columnwidth]{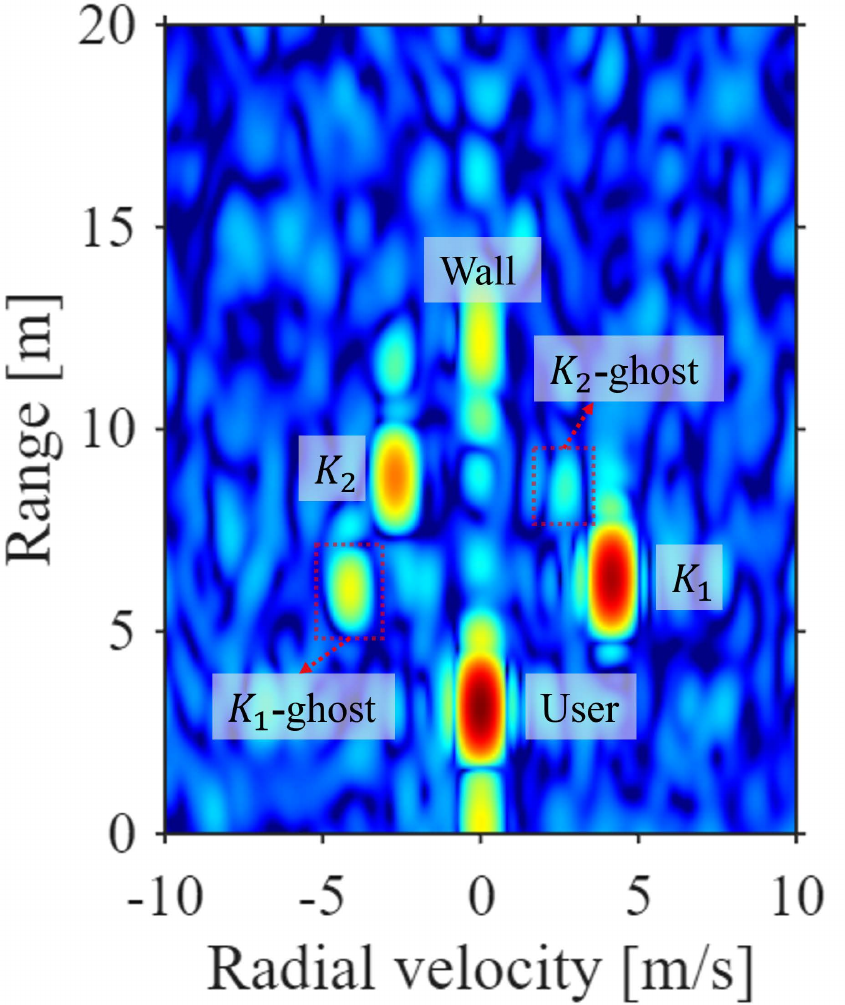}%
}\hfill
\subfigure[]{%
    \includegraphics[height=0.54\columnwidth]{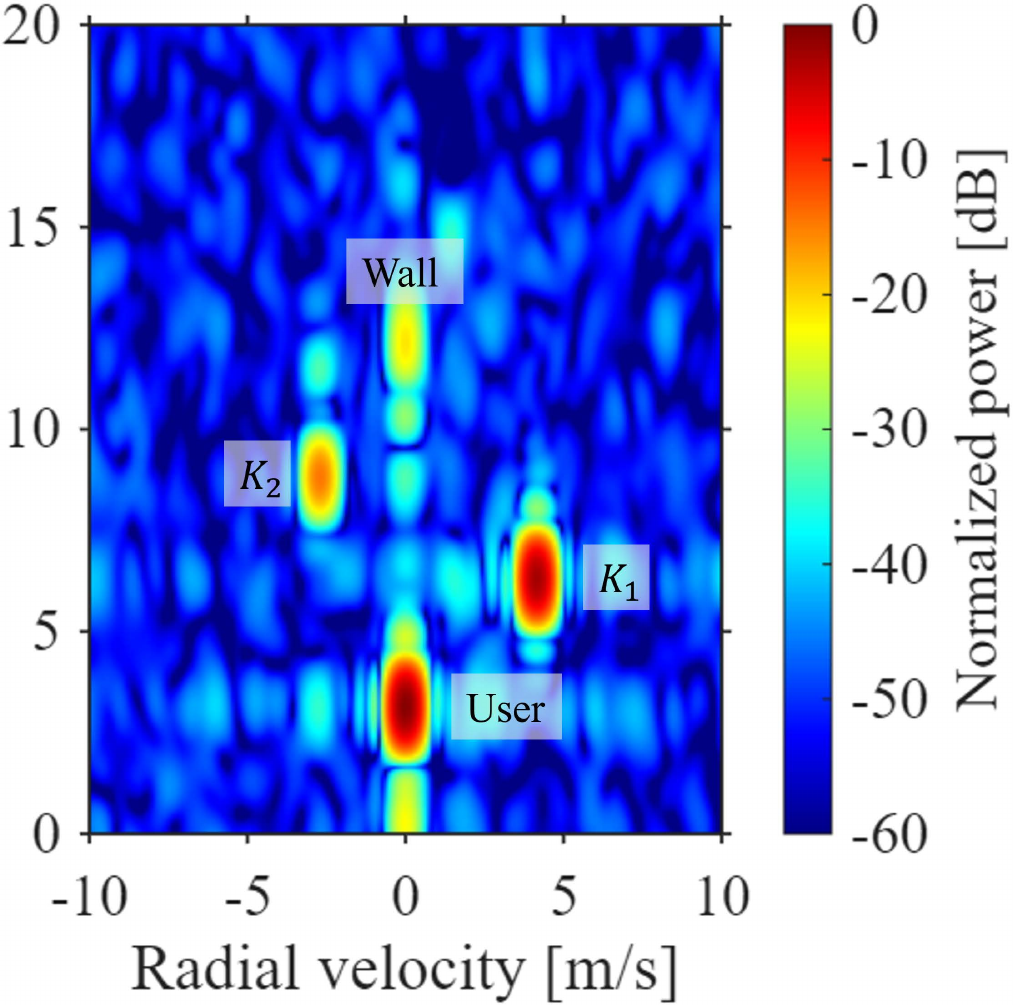}%
}
\caption{Measured range-Doppler maps of the indoor scene: (a) Uncompensated IQI and (b) proposed SIL compensation.}
\label{fig:otaRd}
\end{figure}

\begin{figure}[t!]
\centering
\includegraphics[width=0.9\columnwidth]{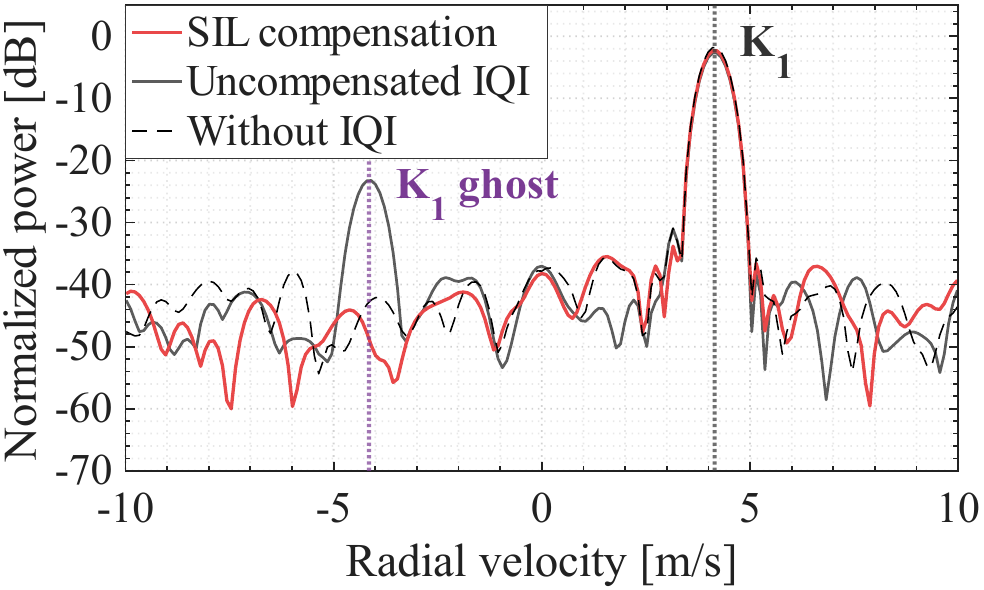}
\caption{Velocity profile of the measured range-Doppler map at the range of $K_1$.}
\label{fig:otaCut}
\end{figure}

Fig.~\ref{fig:otaRd} compares the uncompensated and compensated range-Doppler maps of one frame, in which $K_1$ approaches at $4.15$~m/s at $6.3$~m and $K_2$ moves away from the node. Without compensation, each person produces a ghost at the opposite velocity and the same range, as described by \eqref{eq:oppositeDopplerPower}. The proposed compensation removes both ghosts while preserving the echoes of the persons, the user receiver, and the wall. In the velocity profile at the range of $K_1$ in Fig.~\ref{fig:otaCut}, the uncompensated ghost appears $20.5$~dB below the peak of $K_1$, whereas only the background remains at the mirrored velocity after compensation, as in the ideal-hardware cut.

Over the frames in which $K_1$ moves faster than $2$~m/s between $4$ and $9.5$~m, the median power of the ghost target relative to the peak of $K_1$ is $-19.8$~dB for uncompensated IQI, in agreement with the $-19.6$~dB predicted by \eqref{eq:oppositeDopplerPower}. The proposed compensation lowers it to $-37.7$~dB, which matches the $-37.6$~dB of ideal hardware without IQI. 

\subsection{Modulation Dependency of the IQI-Induced Interference}

\begin{figure}[t!]
\centering
\subfigure[]{%
    \includegraphics[width=0.48\columnwidth]{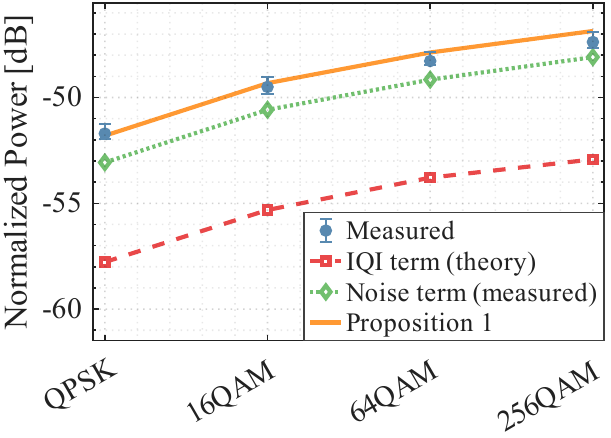}%
}\hfill
\subfigure[]{%
    \includegraphics[width=0.48\columnwidth]{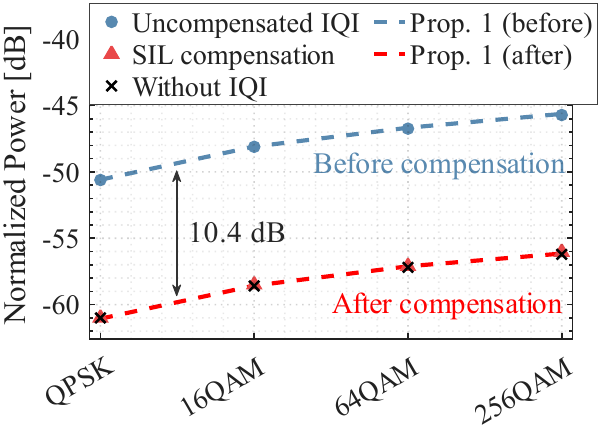}%
}
\caption{Measured floor of the range-Doppler maps for different modulation schemes, compared with Proposition~\ref{prop:modulationFloor}. (a) Uncompensated IQI with the moving persons. (b) Static scene, before and after the proposed compensation.}
\label{fig:otaFloor}
\end{figure}

Fig.~\ref{fig:otaFloor}(a) compares the measured floor of the uncompensated range-Doppler maps with Proposition~\ref{prop:modulationFloor} for the four modulation schemes of the estimation stage. The IQI term of the prediction is the first term of $\mathcal F(\tau)$ in \eqref{eq:Fterm}, computed from the applied IQI and the measured echoes. The noise term is the noise floor measured without IQI, scaled in proportion to $\nu_{-2}$. From QPSK to 256-QAM, both the measured floor and the predicted terms grow with $\nu_{-2}$, as Proposition~\ref{prop:modulationFloor} predicts and as reported for the noise in \cite{han2026ofdm}. 

Fig.~\ref{fig:otaFloor}(b) shows the static capture. Without moving targets, the IQI-induced floor comes from the images of the static returns, such as the user receiver, the zero-Doppler targets, the wall, and the direct TX-to-RX self-interference. With both terms computed as in Fig.~\ref{fig:otaFloor}(a), the uncompensated floor agrees with Proposition~\ref{prop:modulationFloor} within $0.1$~dB, and the proposed compensation lowers it by approximately $10.4$~dB for every modulation scheme, to the level of ideal hardware without IQI.

\subsection{Downlink Communication Performance}

\begin{figure}[t!]
\centering
\subfigure[]{%
    \includegraphics[width=0.32\columnwidth]{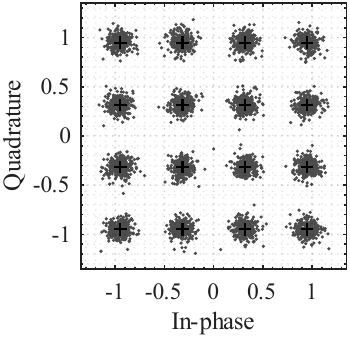}%
}\hfill
\subfigure[]{%
    \includegraphics[width=0.32\columnwidth]{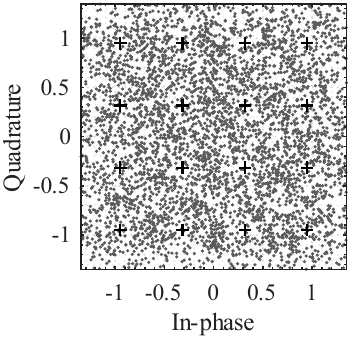}%
}\hfill
\subfigure[]{%
    \includegraphics[width=0.32\columnwidth]{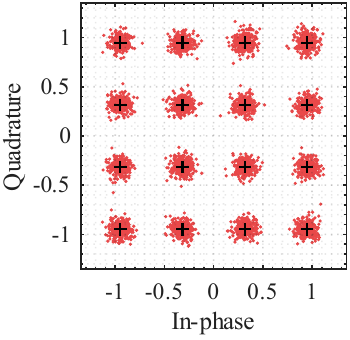}%
}
\caption{Measured 16-QAM symbols at the user receiver: (a) Without IQI, RMS EVM $9.5\%$, (b) uncompensated IQI, $33.3\%$, and (c) proposed compensation, $9.5\%$.}
\label{fig:otaConstellation}
\end{figure}

Fig.~\ref{fig:otaConstellation} shows the 16-QAM symbols received by the user. Without compensation, the TX image spreads each point over the neighboring decision regions, and the RMS EVM of $33.3\%$ is close to the RMS TX image ratio of $31.6\%$ for an IRR of $10$~dB. The TX predistortion obtained from the sensing echo reduces the EVM to $9.5\%$, the same as for ideal hardware without IQI. It reduces the uncoded BER of 16-QAM from $7.6\times10^{-2}$ to $5.7\times10^{-5}$, and that of 64-QAM from $0.17$ to $4.2\times10^{-3}$. Since the user receiver performs no IQI compensation, this improvement results solely from the TX compensator obtained through the sensing echo.

\section{Conclusion} \label{Sec::6}
This paper proposed sensing-in-the-loop (SIL) IQI compensation for frequency-selective TX and RX IQI in OFDM-ISAC systems. We derived the output SINR of each target in closed form, which shows that the IQI-induced interference and the noise after reciprocal filtering grow with the inverse second moment of the payload symbols. Target motion and the known payload separate the true echo from its images. The proposed method therefore estimates the TX and RX IQI coefficients from an ordinary moving-target echo without prior knowledge of the target channel. The resulting compensators suppress the range-Doppler interference and the ghost, improve weak-target detection and parameter estimation, and also remove the TX image from the downlink data. Over-the-air experiments with a $60$-GHz OFDM-ISAC prototype further demonstrated the effectiveness of the proposed method.

\appendices

\section{Proof of Proposition~\ref{prop:modulationFloor}}
\label{app:modulationfloor}
For independent unit-average-power symbols uniformly drawn
from a constellation symmetric about the origin and excluding
zero, $\mathbb E\{X_m[n]\}=\mathbb E\{1/X_m[n]\}=0$.
By \eqref{eq:aterm}--\eqref{eq:Dk},
\begin{equation}
\begin{aligned}
&\mathcal R(\tau_k,v_k)-S_k\\
&=D_k+\frac{1}{NM}\sum\limits_{\substack{n=-N/2}}^{N/2}\sum\limits_{m=0}^{M-1}
\Bigl[\bigl(b_m[n]\rho_m[n]+\widetilde Z_m[n]\bigr)\\
&\hspace{70pt}\times
 e^{j2\pi(f_n\tau_k-2f_{\rm c}mT_{\rm sym}v_k/c)}\Bigr].
\end{aligned}
\label{eq:appFocus}
\end{equation}
For distinct mirror pairs, these identities give
$\mathbb E\{\rho_m[n]\}=0$ and, together with
$\rho_m[n]\rho_m^*[-n]=1$,
\begin{equation}
\mathbb E\{\rho_m[n]\rho_{m'}^*[n']\}
=\delta_{mm'}
\begin{cases}
\nu_{-2}, & n'=n,\\
1, & n'=-n,\\
0, & \text{otherwise}.
\end{cases}
\label{eq:appMoment}
\end{equation}
Applying \eqref{eq:appMoment}, the mean power of the
payload-dependent image contribution is
\begin{equation}
\begin{aligned}
\mathcal F(\tau_k)
={}&\frac{\nu_{-2}}{N^2M^2}\sum\limits_{\substack{n=-N/2}}^{N/2}
\sum\limits_{m=0}^{M-1}|b_m[n]|^2\\
&+\frac{1}{N^2M^2}\sum\limits_{\substack{n=-N/2}}^{N/2}\sum\limits_{m=0}^{M-1}
b_m[n]b_m^*[-n]e^{j4\pi f_n\tau_k}.
\end{aligned}
\label{eq:appImage}
\end{equation}
The velocity phase cancels through $\delta_{mm'}$, and
the second term is real because the mirror terms form
complex-conjugate pairs.

Since the zero-mean receiver noise is independent of the payload,
the image and noise contributions are uncorrelated. Their zero means also eliminate their cross terms with $D_k$.
Symbol independence and $\mathbb E\{1/X_m[n]\}=0$ eliminate
the noise cross terms between distinct samples, giving
a mean noise power of
$\frac{\nu_{-2}}{N^2M}\sum_{n=-N/2}^{N/2}\sigma_{\rm RX}^2[n]$.
Adding this power, $\mathcal F(\tau_k)$, and $|D_k|^2$
in the denominator of \eqref{eq:sinrdef} yields
\eqref{eq:multiFloor}.

\section{Proof of Lemma~\ref{lem:relationVariances}}
\label{app:ratios}

At $\tilde v=v_k$, \eqref{eq:calRegression} and \eqref{eq:calLS} give the
coefficient errors
\begin{equation}
\delta\bm\theta_{k,n}=\widehat{\bm\theta}_{k,n}-\bm\theta_{k,n}=\mathbf{A}_n^\dagger\mathbf{e}_{k,n},
\label{eq:appLsError}
\end{equation}
with the argument $v_k$ suppressed and $\delta c_{\ell,k}[n]$ the entry of
$\delta\bm\theta_{k,n}$ at the position of $c_{\ell,k}[n]$. Relations \eqref{eq:relTX} and \eqref{eq:relRX} remove the unknown coefficients from the relation errors,
\begin{equation}
\begin{aligned}
\widehat c_{2,k}[n]-\kappa_{\rm TX}[n]\widehat c_{1,k}[n]
&=\delta c_{2,k}[n]-\kappa_{\rm TX}[n]\delta c_{1,k}[n],\\
\widehat c_{3,k}[n]-\kappa_{\rm RX}[n]\widehat c_{1,k}^*[-n]
&=\delta c_{3,k}[n]-\kappa_{\rm RX}[n]\delta c_{1,k}^*[-n],
\end{aligned}
\label{eq:appRelationErrors}
\end{equation}
whose variances, with $\bm\Sigma_n$ from \eqref{eq:calLSCovariance}, are
\begin{equation}
\begin{aligned}
\eta_{\rm TX}^2[n]
&=[\bm\Sigma_n]_{c_2,c_2}
+|\kappa_{\rm TX}[n]|^2[\bm\Sigma_n]_{c_1,c_1}\\
&\quad-2\operatorname{Re}\{\kappa_{\rm TX}^*[n][\bm\Sigma_n]_{c_2,c_1}\},\\
\eta_{\rm RX}^2[n]
&=[\bm\Sigma_n]_{c_3,c_3}
+|\kappa_{\rm RX}[n]|^2[\bm\Sigma_{-n}]_{c_1,c_1}\\
&\quad-2\operatorname{Re}\{\kappa_{\rm RX}^*[n]\chi[n]\},
\end{aligned}
\label{eq:appRelationVariances}
\end{equation}
where the conjugate in \eqref{eq:appRelationErrors} makes the cross term the complementary covariance $\chi[n]=\mathbb E\{\delta c_{3,k}[n]\delta c_{1,k}[-n]\}$, which is not an entry of $\bm\Sigma_n$. From
\eqref{eq:design},
\begin{equation}
\mathbf{A}_{-n}^{*}=\mathbf{A}_n\mathbf{J},
\label{eq:appPermutation}
\end{equation}
where the permutation $\mathbf{J}$ selects columns $[5,4,6,2,1,3]$ of
$\mathbf{A}_n$. With \eqref{eq:rxoutputnoise} and proper receiver noise,
\begin{equation}
\begin{aligned}
\mathbb E\{\mathbf{e}_{k,n}\mathbf{e}_{k,-n}\Tt\}&=\widetilde\sigma^2[n]\mathbf{I}_M,\\
\widetilde\sigma^2[n]&=\sigma^2\bigl(
\alpha_{\rm RX}[n]\beta_{\rm RX}[-n]
+\beta_{\rm RX}[n]\alpha_{\rm RX}[-n]\bigr).
\end{aligned}
\label{eq:appMirrorNoise}
\end{equation}
Using \eqref{eq:appPermutation}, $\mathbf{J}\Tt\mathbf{J}=\mathbf{I}_6$, and
$\mathbf{A}_n^\dagger\mathbf{A}_n=\mathbf{I}_6$,
\begin{equation}
\begin{aligned}
\bigl(\mathbf{A}_{-n}^{\rm H}\mathbf{A}_{-n}\bigr)\Tt
&=(\mathbf{A}_n\mathbf{J})^{\rm H}(\mathbf{A}_n\mathbf{J})
=\mathbf{J}\Tt\bigl(\mathbf{A}_n^{\rm H}\mathbf{A}_n\bigr)\mathbf{J},\\
\bigl(\mathbf{A}_{-n}^{\dagger}\bigr)\Tt
&=\mathbf{A}_{-n}^{*}
\bigl[\bigl(\mathbf{A}_{-n}^{\rm H}\mathbf{A}_{-n}\bigr)\Tt\bigr]^{-1}
=\mathbf{A}_n\bigl(\mathbf{A}_n^{\rm H}\mathbf{A}_n\bigr)^{-1}\mathbf{J},\\
\mathbb E\{\delta\bm\theta_{k,n}\delta\bm\theta_{k,-n}\Tt\}
&=\widetilde\sigma^2[n]\mathbf{A}_n^{\dagger}
\bigl(\mathbf{A}_{-n}^{\dagger}\bigr)\Tt
=\widetilde\sigma^2[n]\bigl(\mathbf{A}_n^{\rm H}\mathbf{A}_n\bigr)^{-1}\mathbf{J}.
\end{aligned}
\label{eq:appMirrorCoefficientCovariance}
\end{equation}
Since $\mathbf{J}$ maps the $c_1$ position of $\delta\bm\theta_{k,-n}$ onto the
$c_3$ column, the $(c_3,c_1)$ entry of
\eqref{eq:appMirrorCoefficientCovariance} is
\begin{equation}
\chi[n]=\widetilde\sigma^2[n]
\bigl[\bigl(\mathbf{A}_n^{\rm H}\mathbf{A}_n\bigr)^{-1}\bigr]_{c_3,c_3}.
\label{eq:appChiExact}
\end{equation}
With $\widehat{\mathbf{e}}_{k,n}=\bm\Pi_n^\perp\mathbf{e}_{k,n}$ and
$\bm\Pi_{-n}^{\perp}=(\bm\Pi_n^{\perp})^{*}$, which follows from \eqref{eq:appPermutation},
\begin{equation}
\begin{aligned}
\mathbb E\{\|\widehat{\mathbf{e}}_{k,n}\|_2^2\}
&=\sigma_{\rm res}^2[n]\operatorname{tr}\{\bm\Pi_n^\perp\}
=(M-6)\sigma_{\rm res}^2[n],\\
\mathbb E\{\widehat{\mathbf{e}}_{k,n}\Tt\widehat{\mathbf{e}}_{k,-n}\}
&=\widetilde\sigma^2[n]\operatorname{tr}
\bigl\{\bm\Pi_n^{\perp}{}\Tt\bm\Pi_{-n}^{\perp}\bigr\}
=(M-6)\widetilde\sigma^2[n].
\end{aligned}
\label{eq:appResidualTraces}
\end{equation}
Substituting $\widetilde\sigma^2[n]=\widehat{\mathbf{e}}_{k,n}\Tt\widehat{\mathbf{e}}_{k,-n}
/(M-6)$ into \eqref{eq:appChiExact} gives
\eqref{eq:calMirrorCovariance}, and replacing $\bm\Sigma_n$, $\chi[n]$, and
$\kappa_i[n]$ in \eqref{eq:appRelationVariances} by
$\widehat{\bm\Sigma}_n$, $\widehat\chi[n]$, and $\check\kappa_i[n]$ gives
\eqref{eq:calRelationVariances}.

\section{{Proof of Proposition~\ref{prop:velocity}}}
\label{app:velocity}
{At $\tilde v=v_k$, $\mathbb E\{X_m[n]\}=0$ from Appendix~\ref{app:modulationfloor} and \eqref{eq:txsymbol} give $\mathbb E\{|X_m[\pm n]|^2\}=1$ and $\mathbb E\{X_m^*[n]X_m^*[-n]\}=0$. With the argument $v_k$ suppressed, \eqref{eq:design} gives
\begin{equation}
\mathbb E\{\mathbf A_n^{\rm H}\mathbf A_n\}=\begin{bmatrix}\mathbf V^{\rm H}\mathbf V&\mathbf 0\\ \mathbf 0&\mathbf V^{\rm H}\mathbf V\end{bmatrix}.
\label{eq:appGram}
\end{equation}
Since the matrix inverse is convex over positive definite matrices,
\begin{equation}
\mathbb E\bigl\{(\mathbf A_n^{\rm H}\mathbf A_n)^{-1}\bigr\}\succeq\begin{bmatrix}(\mathbf V^{\rm H}\mathbf V)^{-1}&\mathbf 0\\ \mathbf 0&(\mathbf V^{\rm H}\mathbf V)^{-1}\end{bmatrix}.
\label{eq:appJensen}
\end{equation}
By \eqref{eq:calLSCovariance} and the positions of the coefficients in \eqref{eq:calCoefficientVector},
\begin{equation}
\begin{aligned}
\mathbb E\{|\delta c_{1,k}[n]|^2\}&\geq\sigma_{\rm res}^2[n]\bigl[(\mathbf V^{\rm H}\mathbf V)^{-1}\bigr]_{1,1},\\
\mathbb E\{|\delta c_{2,k}[n]|^2\}&\geq\sigma_{\rm res}^2[n]\bigl[(\mathbf V^{\rm H}\mathbf V)^{-1}\bigr]_{1,1},\\
\mathbb E\{|\delta c_{3,k}[n]|^2\}&\geq\sigma_{\rm res}^2[n]\bigl[(\mathbf V^{\rm H}\mathbf V)^{-1}\bigr]_{2,2}.
\end{aligned}
\label{eq:appBound}
\end{equation}
Exchanging the first two columns of $\mathbf V$ gives $\mathbf V^*$, so the two diagonal entries in \eqref{eq:appBound} are equal. Since the first column $\mathbf d(v_k)$ of $\mathbf V$ satisfies $\|\mathbf d(v_k)\|_2^2=M$,
\begin{equation}
\bigl[(\mathbf V^{\rm H}\mathbf V)^{-1}\bigr]_{1,1}\geq\frac{1}{[\mathbf V^{\rm H}\mathbf V]_{1,1}}=\frac{1}{M},
\label{eq:appMinimum}
\end{equation}
which proves the proposition. At $|v_k|=\Delta v$, $d_m(v_k)=e^{\pm j2\pi m/M}$ gives
\begin{equation}
\sum_{m=0}^{M-1}d_m(v_k)=\sum_{m=0}^{M-1}d_m^2(v_k)=0,
\label{eq:appOrthogonal}
\end{equation}
so $\mathbf V^{\rm H}\mathbf V=M\mathbf I_3$ and the bound equals $\sigma_{\rm res}^2[n]/M$. Finally, the Cauchy--Schwarz inequality with the vector $[1,-1,0]\Tt$ gives
\begin{equation}
\bigl[(\mathbf V^{\rm H}\mathbf V)^{-1}\bigr]_{1,1}\geq\frac{1}{\|\mathbf d(v_k)-\mathbf d^*(v_k)\|_2^2},
\label{eq:appDiverge}
\end{equation}
which diverges as $v_k\to0$, since $\mathbf d^*(v_k)$ approaches $\mathbf d(v_k)$.}

\section{Proof of Lemma~\ref{lem:residualArtifacts}}
\label{app:compensation}

With the chain index $i$ suppressed and
$\kappa=\kappa_i[n]$, $\kappa_{-n}=\kappa_i[-n]$, and likewise for $\widehat\kappa$, the two matrix products in
\eqref{eq:compensationApplication} and \eqref{eq:compensationApplicationRX} are
\begin{equation}
\begin{aligned}
\mathbf{Q}\widehat{\mathbf{Q}}^{-1}
&=\frac{1}{1-\widehat\kappa\widehat\kappa_{-n}^*}
\begin{bmatrix}
1-\kappa\widehat\kappa_{-n}^*&\kappa-\widehat\kappa\\
\kappa_{-n}^*-\widehat\kappa_{-n}^*&1-\kappa_{-n}^*\widehat\kappa
\end{bmatrix},\\
\widehat{\mathbf{Q}}^{-1}\mathbf{Q}
&=\frac{1}{1-\widehat\kappa\widehat\kappa_{-n}^*}
\begin{bmatrix}
1-\kappa_{-n}^*\widehat\kappa&\kappa-\widehat\kappa\\
\kappa_{-n}^*-\widehat\kappa_{-n}^*&1-\kappa\widehat\kappa_{-n}^*
\end{bmatrix}.
\end{aligned}
\label{eq:appCascades}
\end{equation}
Normalizing the image entry by the direct entry as in \eqref{eq:btratio} and \eqref{eq:qrratio},
\begin{equation}
\frac{[\mathbf{Q}\widehat{\mathbf{Q}}^{-1}]_{1,2}}{[\mathbf{Q}\widehat{\mathbf{Q}}^{-1}]_{1,1}}
=\frac{[\widehat{\mathbf{Q}}^{-1}\mathbf{Q}]_{1,2}}
{[\widehat{\mathbf{Q}}^{-1}\mathbf{Q}]_{2,2}}
=\frac{\kappa-\widehat\kappa}{1-\kappa\widehat\kappa_{-n}^*}
=\kappa_{\rm res},
\label{eq:appResidualRatio}
\end{equation}
which is \eqref{eq:residualLeakage}. The remaining entries give $\kappa_{{\rm res},-n}^*$, and therefore
\begin{equation}
\mathbf{Q}_{\rm TX}\widehat{\mathbf{Q}}_{\rm TX}^{-1}
=\bm\Delta_{\rm TX}\mathbf{Q}_{\rm TX,res},\qquad
\widehat{\mathbf{Q}}_{\rm RX}^{-1}\mathbf{Q}_{\rm RX}
=\mathbf{Q}_{\rm RX,res}\bm\Delta_{\rm RX},
\label{eq:appStructurePreserved}
\end{equation}
with $\bm\Delta_i$ diagonal and $\mathbf{Q}_{i,\rm res}$ equal to
$\mathbf{Q}_i$ of \eqref{eq:compensationMatrices} with $\kappa_i$ replaced by $\kappa_{i,\rm res}$. In the vector form of \eqref{eq:compensationApplication} and \eqref{eq:compensationApplicationRX}, \eqref{eq:txiqi} and \eqref{eq:rxiqi} read $\bm\Lambda_{\rm TX}[n]\mathbf Q_{\rm TX}[n]\mathbf x_m[n]$ and $\mathbf Q_{\rm RX}[n]\bm\Lambda_{\rm RX}[n]\mathbf r_m[n]$. By \eqref{eq:appStructurePreserved}, the compensated chains have the same form with $\mathbf Q_i$ replaced by $\mathbf Q_{i,\rm res}$ and the direct responses $\bm\Lambda_{\rm TX}\bm\Delta_{\rm TX}$ and $\bm\Delta_{\rm RX}\bm\Lambda_{\rm RX}$. The compensated transceiver therefore follows \eqref{eq:txiqi} and \eqref{eq:rxiqi} with the IQI coefficients $\kappa_{i,\rm res}[n]$, and Proposition~\ref{prop:modulationFloor} applies to it with these responses. Replacing $\kappa_i[n]$ by $\kappa_{i,\rm res}[n]$ in \eqref{eq:oppositeDopplerPower} gives \eqref{eq:residualGhost}.

\bibliographystyle{IEEEtran}
\bibliography{IEEEabrv,reference}
\end{document}